\documentclass[a4paper,11pt]{article}
\usepackage[a4paper,margin=1.5cm,includefoot,footskip=0.9cm]{geometry}
\pdfoutput=1
\input{glyphtounicode}\pdfgentounicode=1
\usepackage[utf8]{inputenc}
\usepackage[english]{babel}
\usepackage[T1]{fontenc}
\usepackage{lmodern}
\usepackage{microtype}
\usepackage{amsmath,amssymb,amsthm,mathtools}
\usepackage{graphicx}
\usepackage{booktabs}
\usepackage{tikz}
\usetikzlibrary{arrows.meta}
\usepackage{algorithm}
\usepackage{algpseudocode}
\usepackage[numbers,sort&compress]{natbib}
\usepackage[hidelinks]{hyperref}
\hypersetup{pdftitle={Decoherence Turns Logarithmic Regret into Square-Root Regret in Online Quantum Control},pdfauthor={Deming Yuan, Guodong Shi}}

\newtheorem{theorem}{Theorem}
\newtheorem{lemma}{Lemma}
\newtheorem*{lemmaprime}{Lemma 2$'$}
\theoremstyle{definition}
\newtheorem{definition}{Definition}
\newtheorem{assumption}{Assumption}
\theoremstyle{remark}
\newtheorem{remark}{Remark}

\newcommand{\id}{\mathsf{I}}
\newcommand{\tr}{\operatorname{Tr}}
\newcommand{\E}{\mathbb{E}}
\newcommand{\Var}{\operatorname{Var}}
\newcommand{\Reg}{\mathrm{Reg}}
\newcommand{\cE}{\mathcal{E}}
\newcommand{\cJ}{\mathcal{J}}
\newcommand{\cM}{\mathcal{M}}
\newcommand{\cY}{\mathcal{Y}}
\newcommand{\ket}[1]{|#1\rangle}
\newcommand{\bra}[1]{\langle#1|}
\newcommand{\abar}{\bar a}
\newcommand{\astar}{a_\star}
\newcommand{\DG}{\Delta\mathsf{G}}
\newcommand{\FQ}{F_{Q}}
\newcommand{\sinc}{\operatorname{sinc}}
\newcommand{\eqdef}{\coloneqq}
\newcommand{\psp}{\psi^{\perp}}
\newcommand{\brho}{\boldsymbol{\rho}}
\newcommand{\sG}{\mathsf{G}}
\newcommand{\sS}{\mathsf{S}}
\newcommand{\sPsi}{\mathsf{\Psi}}
\newcommand{\sPi}{\mathsf{\Pi}}
\newcommand{\sE}{\mathsf{E}}
\newcommand{\sU}{\mathsf{U}}
\newcommand{\sZ}{\mathsf{Z}}
\allowdisplaybreaks[2]
\begin{document}

\title{Decoherence Turns Logarithmic Regret into Square-Root Regret\\ in Online Quantum Control}
\author{Deming Yuan \quad and \quad Guodong Shi}
\date{}
\maketitle
\begingroup
\renewcommand{\thefootnote}{}
\begin{NoHyper}\footnotetext{D.~Yuan is with the School of Automation, Nanjing University of Science and Technology, Nanjing 210094, China (e-mail: \texttt{dmyuan1012@gmail.com}). G.~Shi is with the Australian Centre for Robotics, The University of Sydney, NSW 2006, Australia (e-mail: \texttt{guodong.shi@sydney.edu.au}).}\end{NoHyper}
\endgroup

\begin{abstract}
\noindent
Online learning of quantum states charges a learner for the measurements it makes on a static state.
We extend this setting to the online control of a quantum system. In every round a controller compensates an unknown Hamiltonian phase, the system decoheres at a known rate $\gamma\ge0$, and a projective measurement that checks the target state ends the round. The regret counts the failed checks in excess of those of an oracle controller that knows the phase.
For a $d$-level system with a known generator and a known probe state under depolarizing noise, we show that the minimax regret over $T$ rounds is $\Theta(\sigma_0\sqrt T+\log T)$, where $\sigma_0^2$ is the variance per round of the oracle's number of failed checks, and we give explicit constants for both terms. Without decoherence the regret is logarithmic, with leading constant at least $\tfrac14$ in every dimension; with decoherence a qubit incurs at least $\sigma_0\sqrt{T/2}$ excess failures to leading order.
The lower bound holds for every adaptive policy, including policies that apply before the check any quantum instrument that maps the maximally mixed state to itself on average.
Its proof bounds the Fisher information about the phase that one round can obtain by a constant multiple of the regret of that round, with a constant that is finite if and only if the system decoheres, and converts this bound into a bound on the regret with a van Trees inequality whose test function rotates with the phase.
A stochastic-approximation controller that probes in pairs displaced symmetrically about its estimate attains the bound at every phase within constant factors.
Simulations on Ramsey cycles confirm the bounds.
\end{abstract}

\section{Introduction}\label{sec:intro}

\subsection{Online Control of Unknown Quantum Systems}\label{sec:setting}
Online learning of quantum states asks how well a learner can predict the outcomes of measurements on an unknown quantum state while it learns from them~\cite{Aaronson2019,Chen2024adaptive}.
In the multi-armed quantum bandit the learner pays for its own measurements. In every round it measures a fresh copy of the state with an observable of its choice and is charged the gap between the expected reward of that observable and that of the best one~\cite{Lumbreras2022}; this regret grows polylogarithmically in the number of rounds for pure states measured with rank-one projectors~\cite{Lumbreras2024pure,Lumbreras2026anyd,LumbrerasTomamichel2024}, and as its square root for mixed states~\cite{Lumbreras2022}.
This paper asks the same question for control. The unknown is then a parameter of the dynamics of a quantum system that a controller must keep compensating, and the loss is the failure of a verification measurement that the system performs in every round.

\begin{figure}[t]
\centering
\begin{tikzpicture}[>=Stealth, font=\footnotesize,
  gate/.style={draw=black!70, fill=black!5, minimum height=9mm, inner sep=3pt, align=center}]
\node[font=\normalsize\bfseries] at (-0.55,1.85) {a};
\node (in) at (0,0) {$\ket{\psi_0}$};
\node[gate, minimum width=50mm] (P) at (3.35,0) {plant, for a time $\tau$\\[1pt] $\dot\brho=-i[(\omega+v)\sG,\brho]+\gamma(\id/d-\brho)$};
\node[gate, minimum width=15mm] (I) at (7.05,0) {instrument\\ $\cE$};
\node[gate, minimum width=13mm] (Ch) at (8.95,0) {check\\ $\psi_0$\,?};
\node[gate, minimum width=34mm] (K) at (5.9,-1.75) {controller\\ (classical memory)};
\draw[->] (in) -- (P); \draw[->] (P) -- (I); \draw[->] (I) -- (Ch);
\draw[->] (Ch.south) |- (K.east);
\node[anchor=east] at (8.80,-1.15) {pass\,/\,fail};
\draw[->] (K.west) -| (P.south);
\node[anchor=east] at (3.3,-1.15) {control $v$};
\draw[->, black!70] (I.north) -- ++(0,0.42) node[above] {outcome $y$};
\node[anchor=south] at (3.35,0.56) {closed: $\gamma=0$\qquad open: $\gamma>0$};
\node[anchor=north east, align=right] at (9.7,-2.35) {loss of the round $=\Pr(\text{fail})=p_0+R$};
\begin{scope}[xshift=13.55cm, yshift=-2.35cm]
\node[font=\normalsize\bfseries] at (-3.3,4.2) {b};
\draw[black!70] (-2.35,0) -- (2.35,0);
\draw[black!70] (-2.35,0) -- (-2.35,3.25);
\foreach \y/\l in {0/0, 1.5/{\tfrac12}, 3.0/1} {\draw[black!70] (-2.35,\y) -- ++(-0.07,0) node[left] {$\l$};}
\foreach \x/\l in {-1.948/{-\pi}, 0/0, 1.948/{\pi}} {\draw[black!70] (\x,0) -- ++(0,-0.07) node[below] {$\l$};}
\draw[black!45, dashed] (-2.35,0.45) -- (2.35,0.45);
\draw[line width=0.9pt, black!45, domain=-3.6:3.6, samples=90, smooth, variable=\x] plot ({0.62*\x}, {3.0*(0.5-0.5*cos(\x r))});
\draw[line width=0.9pt, domain=-3.6:3.6, samples=90, smooth, variable=\x] plot ({0.62*\x}, {3.0*(0.5-0.35*cos(\x r))});
\fill[black!45] (0,0) circle (1.6pt);
\fill (0,0.45) circle (1.6pt);
\draw[<->, black!70] (0.744,0.45) -- (0.744,1.12);
\node[anchor=west] at (0.76,0.80) {$R$};
\node[anchor=west, black!70] at (-2.32,0.64) {$p_0$};
\node[anchor=west, black!55] at (2.27,2.92) {closed};
\node[anchor=west] at (2.27,2.36) {open};
\node at (0,-0.72) {phase error $\delta=\theta-u$};
\node[rotate=90] at (-3.12,1.6) {$\Pr(\text{fail})$};
\end{scope}
\end{tikzpicture}
\caption{\textbf{a}, One round. The plant evolves for a time $\tau$ under the control $v$; the controller may then apply an admissible instrument (Definition~\ref{def:instrument}) and record its outcome $y$; the check $\{\sPsi_0,\id-\sPsi_0\}$ tests whether the plant is in the target state $\sPsi_0$, and the controller records its outcome. In a unitary round the instrument is a frame update alone.
\textbf{b}, Failure probability of the check in a unitary round against the phase error $\delta=\theta-u$, for a qubit probe that is a balanced superposition of the two eigenvectors of $\sG$ (the Ramsey cycle of Section~\ref{sec:ramsey}). Without decoherence (grey, $\gamma=0$) the oracle frame update $u=\theta$ passes the check with certainty, and the outcome of the check is deterministic there; with decoherence (black, $\gamma>0$, contrast $r=0.7$) the failure probability $p_0$ remains. The regret $R$ of a round is its failure probability in excess of $p_0$.}
\label{fig:task}
\end{figure}
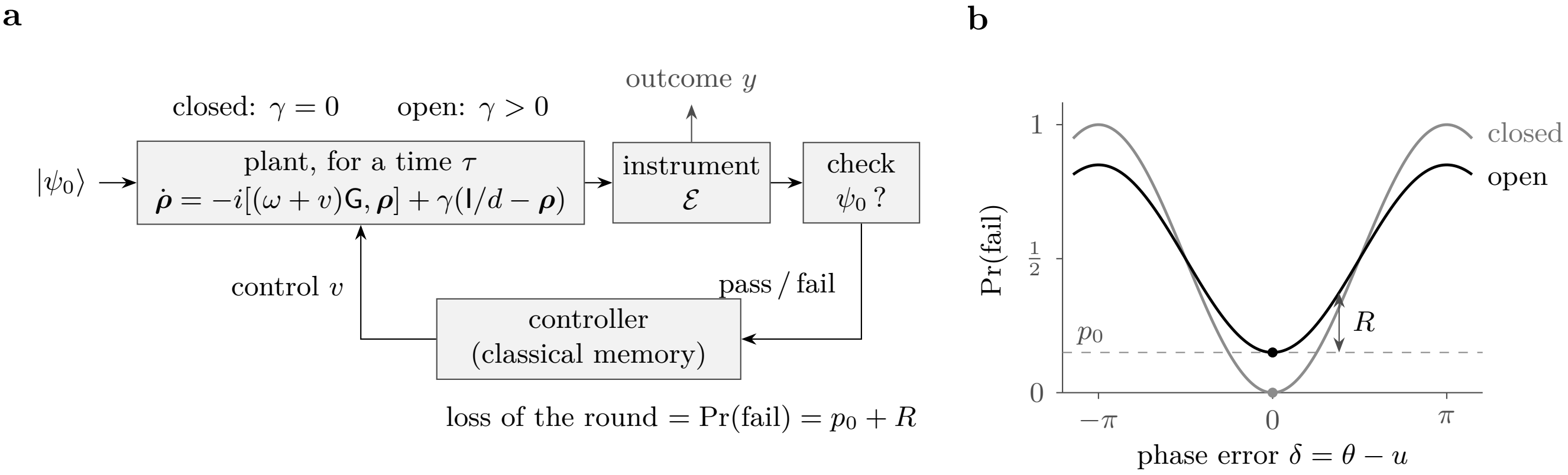

A $d$-level quantum system, the plant, rotates under a known Hermitian generator $\sG$ at an unknown frequency and decoheres under depolarizing noise at a known rate $\gamma\ge0$.
In every round the plant is prepared in a known probe state $\ket{\psi_0}$ and evolves for a fixed time, during which it acquires an unknown phase $\theta$.
The controller then applies a quantum instrument of its choice, which contains a frame update $u$ that compensates $\theta$ and may contain a measurement, and the round ends with the \emph{check}, the projective measurement onto $\ket{\psi_0}$ and its orthogonal complement (Fig.~\ref{fig:task}a).
A failed check is a \emph{detection event}.
Because of decoherence, even the \emph{oracle} policy, which knows $\theta$ and sets $u=\theta$, fails the check with a probability $p_0$ in every round; $p_0=0$ exactly when $\gamma=0$.
The regret of a policy over $T$ rounds is its expected number of detection events in excess of the oracle's,
\begin{equation}\label{eq:introregret}
  \E\,\Reg_T=\E\sum_{t=1}^T\Bigl(\Pr\bigl(\text{check $t$ fails}\bigm|\text{records of rounds }1,\dots,t-1\bigr)-p_0\Bigr),
\end{equation}
where the expectation is over the phase $\theta$, drawn from a prior distribution, and over the outcomes of the measurements.
For an interval $\Theta_0$ of phases, the \emph{minimax regret}
\begin{equation}\label{eq:introminimax}
  M_T=\inf_{\text{policies}}\ \sup_{\theta\in\Theta_0}\ \E_\theta\Reg_T
\end{equation}
is the smallest regret that a policy can guarantee at every $\theta\in\Theta_0$, where $\E_\theta$ is the expectation at a fixed phase $\theta$.
We ask, for every $\gamma\ge0$, how fast the regret of every policy must grow with $T$, with which constant, and which policy attains this growth.
Section~\ref{sec:problem} states the problem formally.

The problem shows the dual effect of control~\cite{Feldbaum1960} in a quantum form.
Every round both compensates $\theta$ and tests the compensation, and an instrument that extracts information about $\theta$ disturbs the state on which the check is made.
Quantum processors, sensors and clocks face this problem when they must stay calibrated while they run~\cite{Shulman2014,Berritta2025,Magann2026,Sivak2026}.
Calibration measurements made separately from the computation cost time, whereas calibration from the computation itself costs errors, and the regret counts these errors.

\subsection{Main Results}\label{sec:results}
Our main result is that decoherence turns logarithmic regret into square-root regret. The minimax regret~\eqref{eq:introminimax} satisfies
\begin{equation}\label{eq:dichotomy}
  M_T=\begin{cases}
    \Theta(\log T) & \text{if }\gamma=0,\\
    \Theta(\sqrt T) & \text{if }\gamma>0.
  \end{cases}
\end{equation}
A closed plant can thus be controlled online at the cost of logarithmically many excess detection events, whereas decoherence at any rate $\gamma>0$ makes this cost grow as the square root of the number of rounds.
Both regimes are contained in
\begin{equation}\label{eq:main}
  M_T=\Theta\bigl(\sigma_0\sqrt T+\log T\bigr),
\end{equation}
where $\sigma_0^2=p_0(1-p_0)$ is the variance per round of the oracle's number of detection events, and both terms have explicit constants.
This variance is the projection noise of the check at the oracle setting, and it vanishes exactly when $\gamma=0$.
With decoherence the regret is therefore, to leading order, a constant multiple of the standard deviation $\sigma_0\sqrt T$ of the oracle's own count.

The two regimes differ in what a round can learn about $\theta$ for the regret it pays.
No round obtains more Fisher information about $\theta$ than the quantum Fisher information $\FQ$ of the decohered probe states (Lemma~\ref{lem:info}).
Without decoherence this limit is approached at almost no cost: a frame update close to the oracle setting fails the check with a probability close to zero, and yet the outcome of the check carries Fisher information close to $\FQ$.
The mean-square error of the estimate can then decrease as $1/t$, the regret of round $t$ is of the order of this error, and the regret adds up to order $\log T$.
With decoherence the check fails with probability $p_0$ even at the oracle setting, and Lemma~\ref{lem:info} gives a second limit: the Fisher information of a round is at most $\kappa$ times its regret, where the constant $\kappa$ is finite exactly when $\gamma>0$.
The information gathered in $t$ rounds is then at most $\kappa$ times the regret paid in them, the regret of the next round is at least inversely proportional to this information, and together these two constraints force the regret to grow as $\sqrt T$.

Theorem~\ref{thm:cost} gives the lower bound with its constants: every policy has Bayesian regret at least $(\abar/\FQ)\ln T$ and, if $\gamma>0$, at least $\sqrt{2\abar/\kappa}\,\sqrt T$, to leading order as $T\to\infty$, where $\abar$ is half the curvature of the failure probability at the oracle setting.
Without decoherence the first constant is $\tfrac14$ in every dimension, and with decoherence the second is $\sigma_0/\sqrt2$ for a qubit.
The proof combines an uncertainty relation for single elements of a positive operator-valued measure (POVM) with a van Trees inequality whose test function rotates with $\theta$ (Lemma~\ref{lem:vt}).

A single policy attains both orders (Theorem~\ref{thm:controller}).
It is a stochastic-approximation policy that probes in pairs displaced symmetrically about its current estimate, with a deterministic schedule, and its regret is at most $(\sqrt2/s)\,\sigma_0\sqrt T+O(\log T)$ at every $\theta\in\Theta_0$, where $s\in(0,1]$ depends on the width of $\Theta_0$ ($s\approx0.93$ in Section~\ref{sec:ramsey}).
For a qubit its constants are within the factor $4/s^2$ of the lower bound without decoherence and within $2/s$ with it, and without decoherence the leading constant of the minimax regret lies between $\tfrac14$ and $s^{-2}$ in every dimension (Remarks~\ref{rem:closedlower} and~\ref{rem:closed}).

The change of order matters even under weak decoherence.
For the Ramsey cycle of Section~\ref{sec:ramsey} with contrast $r=0.99$, so that one per cent of the contrast is lost in every round, the square-root term of the lower bound overtakes the logarithmic term after about $1{,}300$ rounds.
After $10^6$ rounds every policy then incurs at least $49$ excess detection events on average over the prior, whereas without decoherence the policy of Theorem~\ref{thm:controller} incurs at most $12.6$ at every phase.
Simulations confirm the constants; calibration followed by operation, self-guided tomography and a pure-state bandit algorithm incur more regret at long horizons, and Thompson sampling less, without a guarantee.

\subsection{Related Work}\label{sec:related}
Quantum control theory designs controls for a known model~\cite{AltafiniTicozzi2012,WisemanMilburn2010,Koch2022}.
An uncertain model is identified before it is used, by Hamiltonian learning or by calibration measurements~\cite{Granade2012,Shulman2014,Berritta2025}, or a control is learned by reinforcement learning~\cite{Sivak2022}, and the result is judged by the precision of the final estimate or the fidelity of the final control.
In the present problem identification and control share the same rounds, so that every measurement made to learn $\theta$ is paid for in failures of the task, and performance is measured by the cumulative number of these failures.
Our lower bound applies to every policy, including policies that choose quantum instruments from the past records, so it limits every controller of the plant.
Processors are already calibrated from the detection events of their own operation, including the syndromes of error correction, while they compute~\cite{Kelly2016,Magann2026,Sivak2026,GongHu2026}; the regret measures the errors that this calibration costs.

Regret is the usual measure of performance in the online control of classical systems.
The adaptive linear--quadratic regulator incurs regret of order $\sqrt T$~\cite{AbbasiYadkori2011,SimchowitzFoster2020}, and of order $\log T$ when the optimal policy keeps exciting the unknown parameters~\cite{JedraProutiere2022}; nonstochastic control measures regret against the best policy in hindsight under adversarial disturbances~\cite{Agarwal2019,HazanSingh2022}; and extremum seeking~\cite{KrsticWang2000} steers a plant to the optimum of an unknown map by probing it in closed loop, as Algorithm~\ref{alg:paired} does.
In these classical settings the observation model is part of the plant, whereas here it is quantum: the controller chooses the measurement as well as the input, and what a round can reveal about $\theta$ is bounded by $\FQ$.
Information--disturbance relations~\cite{FuchsPeres1996,Shitara2016} measure the disturbance that such a measurement causes by a fidelity or by a loss of quantum Fisher information, whereas Lemma~\ref{lem:info} measures it in units of regret, through the constant $\kappa$.
The two regimes of~\eqref{eq:dichotomy} are the two orders known from adaptive control.
At the oracle setting the check carries no Fisher information, with or without decoherence, as for an uninformative optimal policy of the adaptive regulator, which forces regret of order $\sqrt T$~\cite{ZiemannSandberg2021}; without decoherence the regret is nevertheless logarithmic, because rounds near the oracle setting are informative at vanishing regret, as near-null measurements of pure states are~\cite{BarndorffNielsenGill2000,Girotti2024}.
In the terminology of bandits, the plant without decoherence is a continuum-armed bandit~\cite{Agrawal1995} whose noise vanishes at the optimum~\cite{LumbrerasTomamichel2024}, and decoherence turns it into one whose noise does not~\cite{Shamir2013}.

Among quantum learning problems, the multi-armed quantum bandit~\cite{Lumbreras2022,Lumbreras2024pure,Lumbreras2026anyd} is the closest to ours.
It has the same online protocol, with rounds on fresh copies, a learner that must explore in order to exploit, and regret measured against the best action in hindsight, which here is the oracle frame update.
For frame updates alone and without decoherence, our loss is the regret of a pure-state bandit whose actions are restricted to the rotated probes $e^{-iu\sG}\ket{\psi_0}$, $u\in\mathbb R$~\cite{Lumbreras2024pure}.
In the bandit, however, the unknown is a state whose statistics are to be predicted, and the reward comes from a measurement that the learner chooses.
Here the unknown is a parameter of the dynamics that must be compensated, the loss is the failure of a check that the task fixes, and decoherence enters as a failure probability $p_0$ that no policy can avoid.
The same differences separate our problem from online learning of quantum states~\cite{Aaronson2019,Chen2024adaptive}, from quantum algorithms that query the loss coherently~\cite{Wan2023} and from reinforcement learning for quantum processes with memory~\cite{LumbrerasRL2026}; our controller acts on a plant that is prepared afresh in every round and obtains one classical record per round.

\subsection{Paper Organization}\label{sec:organization}
Section~\ref{sec:problem} presents the problem setup, Section~\ref{sec:lower} proves the lower bound, Section~\ref{sec:controller} the upper bound, Section~\ref{sec:ramsey} treats the Ramsey cycle, and the proofs are in the appendices.


\section{Problem Formulation}\label{sec:problem}

\subsection{System Model}\label{sec:system}
A $d$-level quantum system, the plant, evolves under the master equation
\begin{equation}\label{eq:plant}
  \dot\brho=-i\bigl[(\omega+v(t))\,\sG,\ \brho\bigr]+\gamma\,\bigl(\id/d-\brho\bigr),
\end{equation}
with a known Hermitian generator $\sG$, an unknown frequency $\omega\in\mathbb R$, a control $v(t)\in\mathbb R$ and depolarizing noise at a known rate $\gamma\ge0$.
The noise term $\gamma(\id/d-\brho)$ is the Lindblad generator~\cite{Lindblad1976,GKS1976} with jump operators $\sqrt{\gamma/d}\,\ket j\!\bra k$, $j,k=1,\dots,d$, and over a time $t$ it applies the depolarizing channel $\brho\mapsto e^{-\gamma t}\brho+(1-e^{-\gamma t})\,\id/d$.
By Schur's lemma it is, up to its rate, the only Lindblad generator that commutes with conjugation by every unitary, so it singles out no basis of the state space; it is also the form to which randomized benchmarking reduces general noise by averaging it over random unitaries, an operation that preserves the average gate fidelity~\cite{Magesan2011}.
On the equator of the Bloch sphere of a qubit it acts as pure dephasing.
The control changes only the coefficient of $\sG$, so it can compensate the accumulated phase but cannot suppress the noise, as a refocusing pulse would.

The plant is operated in rounds, and every round starts from a known pure state $\ket{\psi_0}$, the probe.
The probe must not be an eigenvector of $\sG$, for otherwise $e^{-i\phi \sG}$ would multiply it by a global phase, which no measurement detects; its sensitivity to the phase is the variance of $\sG$ in the probe,
\begin{equation}\label{eq:DG}
  \DG^2\eqdef\bra{\psi_0}\sG^2\ket{\psi_0}-\bra{\psi_0}\sG\ket{\psi_0}^2>0,
\end{equation}
because $|\bra{\psi_0}e^{-i\delta \sG}\ket{\psi_0}|^2=1-\DG^2\delta^2+O(\delta^4)$, and $F_0\eqdef4\DG^2$ is the quantum Fisher information of the pure states $e^{-i\phi \sG}\ket{\psi_0}$ about $\phi$~\cite{BraunsteinCaves1994}.
We write $\sPsi(\phi)\eqdef e^{-i\phi \sG}\ket{\psi_0}\!\bra{\psi_0}e^{i\phi \sG}$ for the probe rotated by the phase $\phi$, and $\sPsi_0\eqdef\sPsi(0)$.

Round $t=1,\dots,T$ prepares the probe, lets the plant evolve for a known time $\tau$ with the control held constant, applies an instrument (Definition~\ref{def:instrument}), and ends with the \emph{check}, the projective measurement $\{\sPsi_0,\id-\sPsi_0\}$ with the outcomes pass and fail; as in quantum error correction, a failed check is called a \emph{detection event}.
After every round the plant is prepared afresh.
Because $\id/d$ commutes with $\sG$, the traceless part of the state satisfies $\tfrac{d}{dt}(\brho-\id/d)=-i[(\omega+v)\sG,\brho-\id/d]-\gamma(\brho-\id/d)$, so decoherence multiplies it by $e^{-\gamma t}$ and leaves its rotation unchanged.
With the control held at $v$, the state at the end of the evolution is therefore
\begin{equation}\label{eq:family}
  r\,\sPsi(\theta-u)+(1-r)\,\id/d,
\end{equation}
where $\theta\eqdef\omega\tau$ is the unknown phase, $u\eqdef-v\tau$ the \emph{frame update} applied by the control, and $r\eqdef e^{-\gamma\tau}\in(0,1]$ the \emph{contrast}, through which alone $\gamma$ enters; $r=1$ exactly when $\gamma=0$.
With probability $r$ the probe has been rotated by $\theta-u$, and with probability $1-r$ it has been replaced by the maximally mixed state.
The frame update can equally be applied after the evolution, as the unitary map $\brho\mapsto e^{iu\sG}\brho\,e^{-iu\sG}$, because it commutes with the evolution under~\eqref{eq:plant}.
We therefore hold the control at $v=0$, so that the state before the instrument is
\begin{equation}\label{eq:rhotheta}
  \brho_\theta\eqdef r\,\sPsi(\theta)+(1-r)\,\id/d ,
\end{equation}
and regard the frame update as part of the instrument.

\subsection{Instruments and Policies}\label{sec:instruments}
\begin{definition}[Admissible instrument]\label{def:instrument}
A \emph{quantum instrument} with outcome set $\cY$~\cite{DaviesLewis1970} is a family $\cE=\{\cE^y\}_{y\in\cY}$ of completely positive linear maps on the complex $d\times d$ matrices whose sum $\cM\eqdef\sum_{y\in\cY}\cE^y$, the \emph{average channel}, is trace preserving; applied to a state $\brho$, it yields the outcome $y$ with probability $\tr\cE^y(\brho)$ and leaves the state $\cE^y(\brho)/\tr\cE^y(\brho)$.
The instrument is \emph{admissible} if $\cY$ is finite and $\cM$ is unital, $\cM(\id)=\id$.
A round is \emph{admissible} if its instrument is, and \emph{unitary} if its instrument is a frame update $\brho\mapsto e^{iu\sG}\brho\,e^{-iu\sG}$, which has a single outcome.
\end{definition}

Unitality means that the instrument maps the maximally mixed state to itself on average.
It may rotate, randomize or measure the plant, but it cannot move the plant towards a particular state.
Admissible instruments include frame updates, random unitaries, dephasing, and the L\"uders measurement $\cE^y(\brho)=\sE_y^{1/2}\brho\,\sE_y^{1/2}$ of every positive operator-valued measure (POVM) with finitely many elements, that is, of positive semidefinite operators $\sE_y$ with $\sum_y\sE_y=\id$.
Resetting or cooling the plant towards $\sPsi_0$ is not admissible, because it would let even the maximally mixed state pass the check, so that checks could be passed without learning $\theta$.
The finiteness of $\cY$ is a technical condition, met by every detector of finite resolution, that makes the Fisher information of a record a finite sum.

\begin{definition}[Policy]\label{def:policy}
The \emph{record} of round $t$ is $z_t\eqdef(y_t,c_t)$, where $y_t$ is the outcome of its instrument and $c_t\in\{\text{pass},\text{fail}\}$ that of its check.
A \emph{policy} chooses the admissible instrument of round $t$ as a function of $z_1,\dots,z_{t-1}$ and of a random variable $\xi$ that is drawn, independently of $\theta$, before the first round.
\end{definition}

\subsection{Regret}\label{sec:regret}
In a unitary round with frame update $u$, the failure probability of the check depends only on the \emph{phase error} $\delta\eqdef\theta-u$ and equals
\begin{align}
  L(\delta)&\eqdef p_0+g(\delta),\label{eq:lossfn}\\
  p_0&\eqdef(1-r)\bigl(1-\tfrac1d\bigr),\label{eq:p0}\\
  g(\delta)&\eqdef r\bigl(1-|\bra{\psi_0}e^{-i\delta \sG}\ket{\psi_0}|^2\bigr).\label{eq:g}
\end{align}
Here $p_0$ is the failure probability of the \emph{oracle} policy, which knows $\theta$ and applies the frame update $u=\theta$ in every round, and $g(\delta)=\abar\,\delta^2+O(\delta^4)$ with $\abar\eqdef r\DG^2$, half the curvature of $L$ at $\delta=0$.

\begin{definition}[Regret]\label{def:regret}
The \emph{regret} of round $t$ is its conditional failure probability in excess of the oracle's,
\begin{equation}\label{eq:regretuse}
  R_t\eqdef\Pr\bigl(c_t=\text{fail}\bigm|z_1,\dots,z_{t-1},\xi,\theta\bigr)-p_0 ,
\end{equation}
and the regret of a policy over $T$ rounds is $\Reg_T\eqdef\sum_{t=1}^TR_t$.
For a prior density $\varpi$ of $\theta$, the \emph{Bayesian regret} is $\E\,\Reg_T$, the expectation over $\theta\sim\varpi$, $\xi$ and the records.
For an interval $\Theta_0\subset\mathbb R$, the \emph{minimax regret} is $M_T\eqdef\inf_{\text{policies}}\sup_{\theta\in\Theta_0}\E_\theta\Reg_T$, where $\E_\theta$ is the expectation at fixed $\theta$.
\end{definition}

By Lemma~\ref{lem:info} below, $R_t\ge0$ for every admissible round, so $\E\,\Reg_T$ is the expected number of detection events in excess of the oracle's.
Under the oracle policy the number of detection events in $T$ rounds has variance $\sigma_0^2T$, with $\sigma_0^2\eqdef p_0(1-p_0)$, which vanishes exactly when $\gamma=0$.
The minimax regret over $\Theta_0$ is at least the Bayesian regret of every prior supported in $\Theta_0$.
The lower bounds use the following condition on the prior.

\begin{assumption}[Prior]\label{ass:prior}
The prior $\varpi$ of $\theta$ is an absolutely continuous probability density on $\mathbb R$ that tends to zero at $\pm\infty$ and has finite Fisher information $J_0\eqdef\int\varpi'(\theta)^2/\varpi(\theta)\,d\theta$.
\end{assumption}

The problem studied in this paper is, for every $\gamma\ge0$, to find a lower bound on the Bayesian regret $\E\,\Reg_T$ that holds for every policy, with its order in $T$ and an explicit constant, and a policy whose regret matches it, up to a constant factor, at every $\theta$ in an interval $\Theta_0$.

\subsection{Measurement Records}\label{sec:records}
Consider an admissible round with instrument $\cE$.
Its outcome $y$, followed by the outcome of the check, has the effects
\begin{align*}
  \sPi_{y,\rm pass}&\eqdef(\cE^y)^\dagger(\sPsi_0),\\
  \sPi_{y,\rm fail}&\eqdef(\cE^y)^\dagger(\id-\sPsi_0),
\end{align*}
where $(\cE^y)^\dagger$ is the adjoint of $\cE^y$ with respect to the Hilbert--Schmidt inner product.
They are positive semidefinite and sum to $\cM^\dagger(\id)=\id$, so they form a POVM $\{\sPi_z\}$ indexed by the records $z=(y,c)$, and the record $z$ has probability $p(z|\theta)=\tr(\sPi_z\brho_\theta)$.
The effects with the label pass sum to
\begin{equation}\label{eq:Shat}
  \hat{\sS}\eqdef\sum_{z\ \mathrm{pass}}\sPi_z=\cM^\dagger(\sPsi_0),
\end{equation}
which is positive semidefinite and, because $\cM$ is unital, has unit trace:
\begin{equation}\label{eq:trS}
  \tr\hat{\sS}=\tr\bigl(\sPsi_0\,\cM(\id)\bigr)=1 .
\end{equation}
The round passes with probability $\tr(\hat{\sS}\brho_\theta)$.
Equation~\eqref{eq:trS} is the only property of admissibility that the proofs use, so every result holds for the larger class of instruments that pass the maximally mixed state with probability $1/d$, as the bare check does, that is, those with $\tr(\sPsi_0\,\cM(\id))=1$.
The two classes produce the same records, since every POVM whose pass effects sum to an operator of unit trace is the record of an admissible round, namely the one that measures it and then prepares $\sPsi_0$ after a pass label and $(\id-\sPsi_0)/(d-1)$ after a fail label, whose average channel satisfies $\cM(\id)=\tr(\hat{\sS})\,\sPsi_0+\tr(\id-\hat{\sS})\,(\id-\sPsi_0)/(d-1)=\id$.

For an admissible round and a phase $\theta$, the regret of the round is
\begin{equation}\label{eq:Rround}
  R(\theta)\eqdef1-\tr(\hat{\sS}\brho_\theta)-p_0 ,
\end{equation}
and its Fisher information about $\theta$ is
\begin{equation}\label{eq:info}
  I(\theta)\eqdef\sum_{z:\,p(z|\theta)>0}\frac{\bigl(\partial_\theta p(z|\theta)\bigr)^2}{p(z|\theta)} .
\end{equation}
The quantum Fisher information $\FQ$ of the states $\brho_\theta$ is the largest Fisher information about $\theta$ that a POVM on $\brho_\theta$ can attain~\cite{BraunsteinCaves1994}.
For the states~\eqref{eq:rhotheta} it does not depend on $\theta$ and equals (Appendix~\ref{app:lem1})
\begin{equation}\label{eq:FQ}
  \FQ=\frac{4\DG^2r^2}{r+2\varepsilon},
\end{equation}
where $\varepsilon\eqdef(1-r)/d$; the eigenvalues of $\brho_\theta$ are $r+\varepsilon$ and $\varepsilon$, and $\FQ=F_0$ when $\gamma=0$.
We also use the constant
\begin{equation}\label{eq:kappadef}
  \kappa\eqdef
  \begin{cases}
    \dfrac{4\DG^2\,r\,(r+2\varepsilon)}{\varepsilon\,(r+\varepsilon)}, & \gamma>0,\\[3mm]
    \infty, & \gamma=0,
  \end{cases}
\end{equation}
which by Lemma~\ref{lem:info} is the supremum of $I(\theta)/R(\theta)$ over admissible rounds; for a qubit $\kappa=4r\DG^2/\sigma_0^2$.
Table~\ref{tab:constants} in Appendix~\ref{app:constants} collects the constants of the paper.

\section{Lower Bound}\label{sec:lower}
A policy that does not know $\theta$ must learn it, and it learns through the Fisher information of its records.
We first bound the Fisher information of a single round (Section~\ref{sec:info}), then the regret of a round chosen from data with a given Bayesian Fisher information (Section~\ref{sec:vt}), and finally the regret of a policy over $T$ rounds (Section~\ref{sec:many}).

\subsection{Fisher Information of a Round}\label{sec:info}
For a unitary round with phase error $\delta$ the record is the outcome of the check, which we write as a Bernoulli random variable $c$, equal to $1$ on fail, with mean $L(\delta)$; its Fisher information $I_c(\delta)$ about $\theta$ satisfies
\begin{equation}\label{eq:hinge}
  L'(\delta)^2=I_c(\delta)\,\Var(c),
\end{equation}
where $\Var(c)=L(\delta)\bigl(1-L(\delta)\bigr)$.
At the oracle setting $\delta=0$ the slope $L'(0)$ vanishes.
Without decoherence the variance vanishes there too, and $I_c(\delta)\to F_0$ as $\delta\to0$~\cite{BarndorffNielsenGill2000,Girotti2024}, so the check remains informative however close the frame update comes to $\theta$.
With decoherence the variance tends to $\sigma_0^2>0$ and $I_c(\delta)\to0$, so the check carries no Fisher information at the setting where the controller should operate.
To learn $\theta$ the controller must therefore operate away from the oracle setting, where the check fails more often; decoherence determines how much more often.

For a qubit this trade can be made explicit.
Only the component of the state of weight $r$ responds to the phase, and in it the projector $\sPsi_0$ has mean $1-R/r$, where $R=g(\delta)$ is the regret of the round.
The Robertson uncertainty relation~\cite{Robertson1929} for $\sPsi_0$ and $\sG$ in this pure state bounds the slope,
\begin{equation*}
  L'(\delta)^2\ \le\ 4\DG^2R\,(r-R),
\end{equation*}
and, because $1-2p_0=r$ for a qubit, the variance of the check exceeds $\sigma_0^2$ by the same term $R(r-R)$:
\begin{equation*}
  \Var(c)=\sigma_0^2+R\,(r-R).
\end{equation*}
Dividing the first relation by the second,
\begin{equation}\label{eq:checkqubit}
  I_c(\delta)\ \le\ \frac{4\DG^2R\,(r-R)}{\sigma_0^2+R\,(r-R)} .
\end{equation}
The right-hand side is at most $4\DG^2r^2$, its value at $R=r/2$, which is $\FQ$ for a qubit; it is also at most $(4r\DG^2/\sigma_0^2)R=\kappa R$.
The check is therefore informative only when its outcome varies more than under the oracle, which requires the frame update to miss $\theta$.

An instrument inserted before the check produces a record with many outcomes, and no single variance plays the role of $\Var(c)$.
It is replaced by an uncertainty relation for each element of the POVM.
Fix $\theta$, let $\psi$ be the unit vector with $\sPsi(\theta)=\ket\psi\!\bra\psi$, and let $\psp$ be the unit vector proportional to $-i(\sG-\bra\psi \sG\ket\psi)\psi$, the direction in which $\psi$ moves as $\theta$ changes (Appendix~\ref{app:lem1}); the dependence on $\theta$ lies in the plane spanned by $\psi$ and $\psp$.
Let $a_z\eqdef\bra\psi\sPi_z\ket\psi$ and $b_z\eqdef\bra{\psp}\sPi_z\ket{\psp}$ be the weights of the effect $\sPi_z$ on $\psi$ and on $\psp$.
The Cauchy--Schwarz inequality gives
\begin{equation}\label{eq:record}
  \bigl(\partial_\theta p(z|\theta)\bigr)^2\le4r^2\DG^2\,a_zb_z ,
\end{equation}
in which the variance of an observable is replaced by the product of the two weights of an effect.
Since $\brho_\theta=r\sPsi(\theta)+\varepsilon\id$, the record has probability $p(z|\theta)\ge(r+\varepsilon)a_z+\varepsilon b_z$.
A record with the label pass therefore contributes at most $4r^2\DG^2b_z/(r+\varepsilon)$ to~\eqref{eq:info}, and a record with the label fail at most $4r^2\DG^2a_z/\varepsilon$.
By~\eqref{eq:Rround}, the fail records have total weight $x\eqdef R(\theta)/r$ on $\psi$.
Admissibility enters only through~\eqref{eq:trS}, which implies that the pass records have total weight at most $x$ on $\psp$; the pass effects can thus put on $\psp$ at most the weight that they take from $\psi$.
Adding the contributions,
\begin{equation}\label{eq:kappa}
  I(\theta)\ \le\ 4r^2\DG^2\,x\Bigl(\frac1{r+\varepsilon}+\frac1\varepsilon\Bigr)=\kappa R(\theta).
\end{equation}

\begin{lemma}[Fisher information of a round]\label{lem:info}
Let $\gamma\ge0$. For every admissible round and every $\theta$:
\begin{enumerate}\setlength{\itemsep}{0pt}
\item[(a)] $0\le R(\theta)\le r$;
\item[(b)] $I(\theta)\le\FQ$;
\item[(c)] $I(\theta)\le\kappa R(\theta)$.
\end{enumerate}
Bounds (b) and (c) are sharp at every $\theta$: the admissible round of Appendix~\ref{app:lem1} that measures in an orthonormal basis containing $\cos\alpha\,\psi+\sin\alpha\,\psp$ and $-\sin\alpha\,\psi+\cos\alpha\,\psp$, and passes the check exactly on the first of these vectors, has $R(\theta)=r\sin^2\alpha$, attains $I(\theta)=\FQ$ at $\alpha=\pi/4$, and satisfies $I(\theta)/R(\theta)\to\kappa$ as $\alpha\to0$.
\end{lemma}

The proof is in Appendix~\ref{app:lem1}.
Bound (b) is the Braunstein--Caves inequality~\cite{BraunsteinCaves1994}, which holds for every POVM; near the target, decoherence keeps it far from attainable, and (c) allows at most $\kappa R(\theta)$.
The bounds hold at each $\theta$ separately, and the rounds that attain them are built from $\psi$ and $\psp$, so they presume $\theta$; for the Ramsey cycle the unitary round attains both at every $\theta$ (Section~\ref{sec:ramsey}).
Without decoherence $\kappa=\infty$ and (c) is void.
A round with $R(\theta)=0$ then carries no Fisher information, but the rounds of the lemma attain $I(\theta)=F_0$ at every $R(\theta)>0$ (Appendix~\ref{app:lem1}), as do, for pure states, measurements close to a null measurement, one whose outcome is certain at the true parameter~\cite{BarndorffNielsenGill2000,Girotti2024}.
With decoherence, (c) limits the information that such rounds obtain to $\kappa$ per unit of regret.

\subsection{Regret of a Round Chosen from Data}\label{sec:vt}
The regret that a lack of information forces follows from a van Trees inequality~\cite{VanTrees1968,GillLevit1995}, the Bayesian Cram\'er--Rao bound obtained by applying the Cauchy--Schwarz inequality to a test function and to the score $\partial_\theta\ln(f\varpi)$, where $f$ is the likelihood of the data.
Here the loss is not an estimation error on the real line, and the test function is the component of the pass effect $\hat{\sS}$ along the derivative $\partial_\theta\sPsi(\theta)$, which rotates with $\theta$; a test function that does not depend on $\theta$, the usual choice, gives a bound that degrades as the prior spreads over a period of $\theta\mapsto\sPsi(\theta)$ (Appendix~\ref{app:lem2}).

\begin{lemma}[Regret of a round chosen from data]\label{lem:vt}
Let $\varpi$ satisfy Assumption~\ref{ass:prior}, and let $\mathbf z$ be a random variable with finitely many values whose conditional probabilities $f(\mathbf z|\theta)$ are continuously differentiable in $\theta$.
Let
\begin{equation}\label{eq:bayesJ}
  \cJ\eqdef J_0+\E\bigl[(\partial_\theta\ln f(\mathbf z|\theta))^2\bigr]
\end{equation}
be the Bayesian Fisher information of $\mathbf z$.
Then every admissible round whose instrument is chosen as a function of $\mathbf z$ has expected regret
\begin{equation}\label{eq:vtmain}
  \E R\ \ge\ \frac{\astar}{\cJ+F_0},
\end{equation}
where $\astar\eqdef r\DG^2/(1+\vartheta)^2$ and $\vartheta\eqdef\sqrt{\langle\tilde \sG^4\rangle-\DG^4}\,/\DG^2$, with $\tilde \sG\eqdef \sG-\bra{\psi_0}\sG\ket{\psi_0}$ and $\langle\cdot\rangle$ the expectation in $\ket{\psi_0}$.
\end{lemma}

The constant $\vartheta$ vanishes when $\ket{\psi_0}$ is a balanced superposition of two eigenvectors of $\sG$, and then $\astar=\abar$.

\subsection{Regret over Many Rounds}\label{sec:many}
By Lemma~\ref{lem:vt}, a policy whose records carry Bayesian Fisher information $\cJ$ must fail at a rate of about $\astar/\cJ$ above $p_0$, whatever instrument it applies.
Let $\theta\sim\varpi$, let $\cJ_t\eqdef J_0+\sum_{t'<t}\E\,I_{t'}$ be the Bayesian Fisher information of the records $z_1,\dots,z_{t-1}$, where $I_{t'}$ is the Fisher information of round $t'$ at the true $\theta$, and let $N_t\eqdef\E\,\Reg_t$.
By the van Trees inequality, $1/\cJ_t$ is a lower bound on the Bayes mean-square error of every estimate of $\theta$ formed from the first $t-1$ records, and Lemma~\ref{lem:vt} gives $\E R_t\ge\astar/(\cJ_t+F_0)$ in every round.
Lemma~\ref{lem:info} limits the growth of $\cJ_t$ in two ways, and each turns this inequality into a recursion (Appendix~\ref{app:thm1}).
First, by (b), $\cJ_{t+1}-\cJ_t\le\FQ\le F_0$, and since $\ln(1+y)\le y$,
\begin{equation*}
  \E R_t\ \ge\ \frac{\astar}{F_0}\cdot\frac{\cJ_{t+1}-\cJ_t}{\cJ_t+F_0}\ \ge\ \frac{\astar}{F_0}\,\ln\frac{\cJ_{t+1}+F_0}{\cJ_t+F_0} ;
\end{equation*}
summing over $t$, $\cJ_t+F_0$ grows at most by the factor $e^{F_0/\astar}$ per unit of expected regret.
Second, by (c), $\cJ_{t+1}\le J_0+\kappa N_t$, hence $N_t-N_{t-1}\ge\astar/(J_0+F_0+\kappa N_{t-1})$, and the convex function $q(N)\eqdef(J_0+F_0)N+\tfrac12\kappa N^2$ satisfies
\begin{equation*}
  q(N_t)-q(N_{t-1})\ \ge\ q'(N_{t-1})\,(N_t-N_{t-1})\ \ge\ \astar ;
\end{equation*}
summing over $t$, $q(N_T)\ge\astar T$, and $\cJ_t$ grows at most linearly in the expected regret.
Growth of the Fisher information that is exponential in the regret yields the order $\ln T$, and linear growth the order $\sqrt T$.
The first argument applies for every $\gamma\ge0$; the second is void for $\gamma=0$, where $\kappa=\infty$.

\begin{theorem}[Lower bound]\label{thm:cost}
Let $\gamma\ge0$, let $\varpi$ satisfy Assumption~\ref{ass:prior}, and let $\theta\sim\varpi$.
Every policy satisfies
\begin{equation}\label{eq:lowerlog}
  \liminf_{T\to\infty}\frac{\E\,\Reg_T}{\ln T}\ \ge\ \frac{\abar}{\FQ}=\frac{r+2\varepsilon}{4r}
\end{equation}
and, if $\gamma>0$,
\begin{equation}\label{eq:lowersqrt}
  \liminf_{T\to\infty}\frac{\E\,\Reg_T}{\sqrt T}\ \ge\ \sqrt{\frac{2\abar}{\kappa}}=\sqrt{\frac{\varepsilon\,(r+\varepsilon)}{2\,(r+2\varepsilon)}} .
\end{equation}
Both bounds also hold for the minimax regret $M_T$ over every interval $\Theta_0$ that contains the support of $\varpi$.
\end{theorem}

The proof is in Appendix~\ref{app:thm1}, which also gives both bounds explicitly at every $T$; the larger of the two explicit bounds is drawn as the dashed lines of Fig.~\ref{fig:bench}.
For $\gamma>0$ bound~\eqref{eq:lowersqrt} dominates as $T\to\infty$ and then implies~\eqref{eq:lowerlog}, but the leading terms are equal only where $\sigma_0\sqrt T$ is of order $\ln T$, so that under weak decoherence the logarithmic bound is the larger one for many rounds, about $1{,}300$ for the Ramsey cycle with $r=0.99$ (Section~\ref{sec:ramsey}).
Under the oracle policy the number of detection events in $T$ rounds has standard deviation $\sigma_0\sqrt T$, so that for a qubit~\eqref{eq:lowersqrt} states that learning online costs at least $1/\sqrt2$ of one standard deviation of this count.
In dimension $d$ the constant $\sqrt{2\abar/\kappa}$ depends on the noise only through the plane of $\psi$ and $\psp$, in which the plant is found with probability $h\eqdef r+2\varepsilon$; failures in the orthogonal complement of this plane carry no information about $\theta$ (Remark~\ref{rem:span}).
The bounds are averages over the prior.
Every policy has phases in the support of $\varpi$ at which its regret is at least the bound, which is why they also bound the minimax regret, but not every phase is costly; the policy that always applies $u=0$, for example, has zero regret at $\theta=0$.

\begin{remark}\label{rem:closedlower}
Without decoherence $r=1$, $\varepsilon=p_0=\sigma_0=0$, $\FQ=F_0$ and $\abar=\DG^2$, and~\eqref{eq:lowerlog} becomes
\begin{equation}\label{eq:closedlog}
  \liminf_{T\to\infty}\frac{\E\,\Reg_T}{\ln T}\ \ge\ \frac14
\end{equation}
for every dimension $d$, generator $\sG$, probe $\ket{\psi_0}$ and prior satisfying Assumption~\ref{ass:prior}.
The constant $\tfrac14=\abar/F_0$ is the ratio of half the curvature of the loss to the quantum Fisher information of the probe.
The regret is logarithmic because the check is noiseless at the oracle setting.
Lemma~\ref{lem:info} then limits the Fisher information of a round only through $F_0$.
By~\eqref{eq:hinge}, a unitary round with a small phase error $\delta\ne0$ obtains Fisher information close to $F_0$ at the regret $g(\delta)\approx\abar\delta^2$, which vanishes with $\delta$, whereas a round of zero regret passes with certainty and obtains none; a null measurement and its limit are different statistical experiments.
The Bayesian Fisher information is then limited only by its rate, at most $F_0$ per round, and by the first argument above $\cJ_t+F_0$ grows at most by the factor $e^{F_0/\astar}$ per unit of expected regret; Fisher information of order $T$, which a regret of order $1/T$ per round requires, therefore costs at least about $\tfrac14\ln T$ excess detection events when $\vartheta=0$.
For a qubit whose states $\sPsi(\theta)$ lie on a great circle of the Bloch sphere and a uniform prior, the optimal fidelity $1-1/(4n)+o(1/n)$ of an estimate of the state from $n$ copies~\cite{Bagan2002} implies the constant $\tfrac14$, because without decoherence the regret of round $n+1$ is one minus the fidelity of its pass effect $\hat{\sS}$, a density operator, as an estimate of $\sPsi(\theta)$.
Theorem~\ref{thm:cost} gives the constant for every prior, dimension, generator and probe, with an explicit bound at every $T$, and for every policy.
\end{remark}

\section{Upper Bound}\label{sec:controller}
A controller that probes at its current estimate does not attain the lower bound.
The loss is even, $L(-\delta)=L(\delta)$, so a detection event at the frame update $u$ indicates that $\theta$ is at some distance from $u$ but not on which side, and a controller that probes at the centre of a posterior distribution symmetric about that centre never moves it.
A null measurement aimed at an estimate thus loses identifiability, which displacing the measurement restores~\cite{Girotti2024}.
Probes must therefore be displaced from the estimate, at a cost in detection events, and the controller has to decide how far to displace them and for how long.

The technique is stochastic approximation~\cite{KieferWolfowitz1952,Spall1992} on pairs of unitary rounds, with a deterministic bound on the mean-square error of the estimate.
Let the estimate $\mu$ have error $e\eqdef\theta-\mu$, and let the two rounds of a pair apply the frame updates $\mu+w$ and $\mu-w$.
The difference of their failure indicators has conditional mean $g(e+w)-g(e-w)\approx4\abar we$ and second moment at most $2\sigma_0^2+2\abar\beta(e^2+w^2)$, where $\beta\eqdef\max\{1-2p_0,0\}$.
If $\E e^2\le m$ before a pair, the displacement $w=\sqrt m$ and the step size (gain) that minimizes the resulting bound on the next mean-square error give $\E e'^2\le m'$, where
\begin{equation}\label{eq:Vrec}
  m'=m-\frac{8\abar^2s^2m^3}{\sigma_0^2+2\abar\beta m}
\end{equation}
and $s\in(0,1]$, defined below, accounts for the curvature of $g$ over $\Theta_0$; the pair has expected regret at most $4\abar m$.
The precision $1/m$ therefore grows in every pair by at least
\begin{equation}\label{eq:Vprec}
  \frac1{m'}-\frac1m\ \ge\ \frac{8\abar^2s^2}{\sigma_0^2/m+2\abar\beta} .
\end{equation}
While $m>\sigma_0^2/(2\abar\beta)$, this increment is at least the constant $2\abar s^2/\beta$, so that $m$ decays as $1/j$ in the number $j$ of pairs and the regret grows logarithmically; once $m<\sigma_0^2/(2\abar\beta)$, the increment is at least $4\abar^2s^2m/\sigma_0^2$, proportional to $m$, so that $m$ decays as $1/\sqrt j$ and the regret grows as $\sqrt T$.
Without decoherence $\sigma_0=0$ and only the first phase occurs.
Algorithm~\ref{alg:paired} runs this schedule.
In it, $\Lambda_{\sG}\eqdef\max\{|\lambda_k-\lambda_l|:p_kp_l>0\}$, where $\lambda_k$ are the eigenvalues of $\sG$ and $p_k$ the weights of $\ket{\psi_0}$ on the corresponding eigenspaces, $\sinc x\eqdef\sin x/x$, and $s\eqdef\sinc(\Lambda_{\sG}w_0)\sinc(2\Lambda_{\sG}w_0)$, which equals $0.927$ for $\Lambda_{\sG}w_0=0.3$.

\begin{algorithm}[b]
\caption{Stochastic approximation on paired probes}\label{alg:paired}
\begin{algorithmic}[1]
\Require interval $\Theta_0=[\hat\theta_0-w_0,\hat\theta_0+w_0]\ni\theta$;\quad known contrast $r$, hence $\abar=r\DG^2$, $\sigma_0^2$, $\beta=\max\{1-2p_0,0\}$;\quad $s=\sinc(\Lambda_{\sG}w_0)\,\sinc(2\Lambda_{\sG}w_0)$
\State $\mu_1\gets\hat\theta_0$,\quad $m_1\gets w_0^2$
\For{$j=1,2,3,\dots$}
  \State $w_j\gets\sqrt{m_j}$,\quad $\eta_j\gets2\abar s\,m_j^{3/2}/(\sigma_0^2+2\abar\beta m_j)$ \Comment{displacement and gain}
  \State round $2j-1$: unitary round with $u=\mu_j+w_j$;\quad $b_j^+\gets1$ if the check fails, else $0$
  \State round $2j$: unitary round with $u=\mu_j-w_j$;\quad $b_j^-\gets1$ if the check fails, else $0$
  \State $\mu_{j+1}\gets$ projection of $\mu_j+\eta_j\,(b_j^--b_j^+)$ onto $\Theta_0$ \Comment{move away from the side that failed}
  \State $m_{j+1}\gets m_j-8\abar^2s^2m_j^3/(\sigma_0^2+2\abar\beta m_j)$ \Comment{bound on the mean-square error of the estimate}
\EndFor
\end{algorithmic}
\end{algorithm}

\begin{theorem}[Upper bound]\label{thm:controller}
Let $\gamma\ge0$, let $\Theta_0=[\hat\theta_0-w_0,\hat\theta_0+w_0]$, and let $\Lambda_{\sG}w_0\le\tfrac35$.
For every $\theta\in\Theta_0$ and every $T\ge1$, Algorithm~\ref{alg:paired}, which uses unitary rounds only and does not need to know $T$, satisfies
\begin{equation}\label{eq:upper}
  \E_\theta\Reg_T\ \le\ \frac{\sqrt2}{s}\,\sigma_0\sqrt T+\frac{\beta}{s^2}\ln\Bigl(1+\frac{2\abar w_0^2T}{\beta}\Bigr)+4\abar w_0^2 ,
\end{equation}
where the logarithmic term is absent if $\beta=0$.
Consequently, for fixed $d$, $\sG$, $\ket{\psi_0}$ and $w_0$, the minimax regret over $\Theta_0$ is $M_T=\Theta(\sigma_0\sqrt T+\log T)$, with constants that remain bounded as $r\to1$.
\end{theorem}

The proof is in Appendix~\ref{app:thm2}.
Differencing the responses to displaced probes goes back to Kiefer and Wolfowitz~\cite{KieferWolfowitz1952}; its descendants, simultaneous-perturbation stochastic approximation~\cite{Spall1992} and self-guided tomography~\cite{Ferrie2014}, come with guarantees on the error of the final estimate, and pairs of displaced projectors also appear in~\cite{Lumbreras2026anyd}.
Theorem~\ref{thm:controller} bounds instead the cumulative regret of the probes themselves, at every $\theta\in\Theta_0$, through a schedule built from the known contrast.
It assumes that $\theta$ is known to lie in an interval $\Theta_0$ with $\Lambda_{\sG}w_0\le\tfrac35$ and that the contrast $r$ is known.

\begin{remark}\label{rem:closed}
Without decoherence $\beta=1$ and $\abar=\DG^2$, and~\eqref{eq:upper} becomes
\begin{equation}\label{eq:closedupper}
  \E_\theta\Reg_T\ \le\ \frac1{s^2}\ln\bigl(1+2\DG^2w_0^2T\bigr)+4\DG^2w_0^2
\end{equation}
at every $\theta\in\Theta_0$ and every $T\ge1$.
With Theorem~\ref{thm:cost} and Remark~\ref{rem:closedlower}, the minimax regret over $\Theta_0$ satisfies
\begin{align}
  \liminf_{T\to\infty}\frac{M_T}{\ln T}&\ \ge\ \frac14,\label{eq:closedlim1}\\
  \limsup_{T\to\infty}\frac{M_T}{\ln T}&\ \le\ \frac1{s^2},\label{eq:closedlim2}
\end{align}
in every dimension and for every generator and probe; both constants are universal, and $s$ depends only on $\Lambda_{\sG}w_0$.
For the known family of states $\sPsi(u)$, which makes the plant a restricted pure-state bandit (Section~\ref{sec:related}), Algorithm~\ref{alg:paired} thus attains a single logarithm with constants that do not depend on $d$, whereas bandit algorithms for an unknown pure state attain regret $O(d^3\log^2T)$~\cite{Lumbreras2024pure,Lumbreras2026anyd}, bounds that Theorem~\ref{thm:controller} does not improve.
Section~\ref{sec:ramsey} checks both constants numerically.
\end{remark}

\begin{remark}\label{rem:span}
For a qubit the constants of Theorem~\ref{thm:controller} exceed those of Theorem~\ref{thm:cost} by the factors $4/s^2$ without decoherence and $2/s$ with it.
In dimension $d\ge3$ the leading constant $\sqrt2\sigma_0/s$ of~\eqref{eq:upper} exceeds $\sqrt{2\abar/\kappa}$ by the larger factor $(2/s)\sqrt{(d-1)h}$, with $h=r+2\varepsilon$, because the fail outcome of the check lumps together the $d-1$ dimensions orthogonal to $\psi_0$, of which only one carries information about $\theta$.
\end{remark}

\section{Application: The Ramsey Cycle}\label{sec:ramsey}
\paragraph{Plant and constants.}
The \emph{Ramsey cycle} is the qubit with $\sG=\sZ/2$, half the Pauli operator $\sZ$, and $\ket{\psi_0}=\ket+$.
The qubit precesses by the unknown phase $\theta$, a frame update $u$ compensates it, and the check measures in the basis $\{\ket+,\ket-\}$, with the outcome $\ket-$ as detection event (Fig.~\ref{fig:task}).
On the equator of the Bloch sphere depolarizing noise acts as pure dephasing, and
\begin{align}
  L(\delta)&=\tfrac12\bigl(1-r\cos\delta\bigr),\label{eq:ramsey}\\
  p_0&=\tfrac12(1-r),\notag\\
  \sigma_0^2&=\tfrac14\bigl(1-r^2\bigr).\notag
\end{align}
The regret of a round is $\tfrac32$ times the amount by which its average gate infidelity~\cite{Nielsen2002} exceeds that of the oracle.
The constants of Sections~\ref{sec:lower} and~\ref{sec:controller} are $\DG^2=\tfrac14$, $\abar=\astar=r/4$, $\FQ=r^2$, $\kappa=r/\sigma_0^2$, $\vartheta=0$, $\Lambda_{\sG}=1$ and $\beta=r$ (Table~\ref{tab:constants}).

\paragraph{Fisher information of the check.}
By~\eqref{eq:hinge}, the check of a unitary round with phase error $\delta$ has the Fisher information
\begin{equation}\label{eq:ramseyinfo}
  I_c(\delta)=\frac{L'(\delta)^2}{L(\delta)\bigl(1-L(\delta)\bigr)}=\frac{r^2\sin^2\delta}{1-r^2\cos^2\delta}
\end{equation}
at the regret $R=r\sin^2(\delta/2)$.
It equals $\FQ=r^2$ at $\delta=\pi/2$, where $R=r/2$, and $I_c(\delta)/R\to4r/(1-r^2)=\kappa$ as $\delta\to0$.
The unitary round thus attains bounds (b) and (c) of Lemma~\ref{lem:info} at every $\theta$, so that no instrument inserted before the check obtains more Fisher information per unit of regret near the target, or more Fisher information at all.
Without decoherence $I_c(\delta)=1=F_0$ for every $\delta\ne0$ and $I_c(0)=0$, as described in Remark~\ref{rem:closedlower}.

\paragraph{Predictions.}
For this plant Theorem~\ref{thm:cost} gives, to leading order and on average over every prior, at least $\ln T/(4r)$ and, for $r<1$, at least $\sigma_0\sqrt{T/2}$ excess detection events, and Theorem~\ref{thm:controller} gives
\begin{equation}\label{eq:ramseyupper}
  \E_\theta\Reg_T\ \le\ \frac{\sqrt2}{s}\,\sigma_0\sqrt T+\frac{r}{s^2}\ln\Bigl(1+\frac{w_0^2T}{2}\Bigr)+rw_0^2
\end{equation}
at every $\theta\in\Theta_0$ and every $T\ge1$.
The leading terms of the two lower bounds are equal where $\sigma_0\sqrt{T/2}=\ln T/(4r)$, at $T\approx1{,}300$ for $r=0.99$, so under weak decoherence the logarithmic term dominates first and the order $\sqrt T$ appears only later.

The inequalities behind these predictions were also checked numerically beyond the Ramsey cycle, for random generators and probes.
Over $72{,}000$ random admissible rounds in $d=2,3,4$, at the contrasts $r=0.5$, $0.9$, $0.99$ and $1$, the largest ratios found were $I/\FQ=1.00000$ and $I/(\kappa R)=0.99996$, and maximizing either ratio numerically gave at most $1.000000$ and $0.999997$, so that bounds (b) and (c) of Lemma~\ref{lem:info} are reached, (c) only in the limit $R\to0$, but never exceeded.
The inequality~\eqref{eq:vtlemma} behind Lemma~\ref{lem:vt} held in $d=2,\dots,5$ for rounds chosen from the prior alone, with a ratio of its two sides of at least $1.002$.
Exact enumeration of all outcome sequences of the first twelve pairs confirmed the induction $\E(\theta-\mu_j)^2\le m_j$ behind Theorem~\ref{thm:controller}, which is tight in the first pair when $\theta$ is at an end of $\Theta_0$.
For forty random qutrits the regret of Algorithm~\ref{alg:paired} stayed below $0.92$ times the bound~\eqref{eq:upper} for $T=10^2,\dots,10^5$.

\paragraph{Simulation set-up.}
We take $r=1$ (no decoherence), $r=0.99$ and $r=0.9$.
The phase is drawn from the prior
\begin{equation*}
  \varpi(\theta)=\frac1{w_0}\cos^2\Bigl(\frac{\pi(\theta-\hat\theta_0)}{2w_0}\Bigr)\quad\text{on }\Theta_0=[\hat\theta_0-w_0,\hat\theta_0+w_0],
\end{equation*}
and $\varpi(\theta)=0$ elsewhere, with $w_0=0.3$; it satisfies Assumption~\ref{ass:prior} with $J_0=\pi^2/w_0^2=109.7$, and $s=0.927$.
Every controller starts from this prior.
We report the expected number of excess detection events in $T\le10^6$ cycles, averaged over the prior; in each run we add up the conditional regrets $R_t=r\sin^2((\theta-u_t)/2)$ of the cycles, which has the same mean as the number of excess detection events and a smaller variance.
Since the unitary round attains Lemma~\ref{lem:info}, every controller uses unitary rounds.

\begin{figure}[t]
\centering
\includegraphics[width=\textwidth]{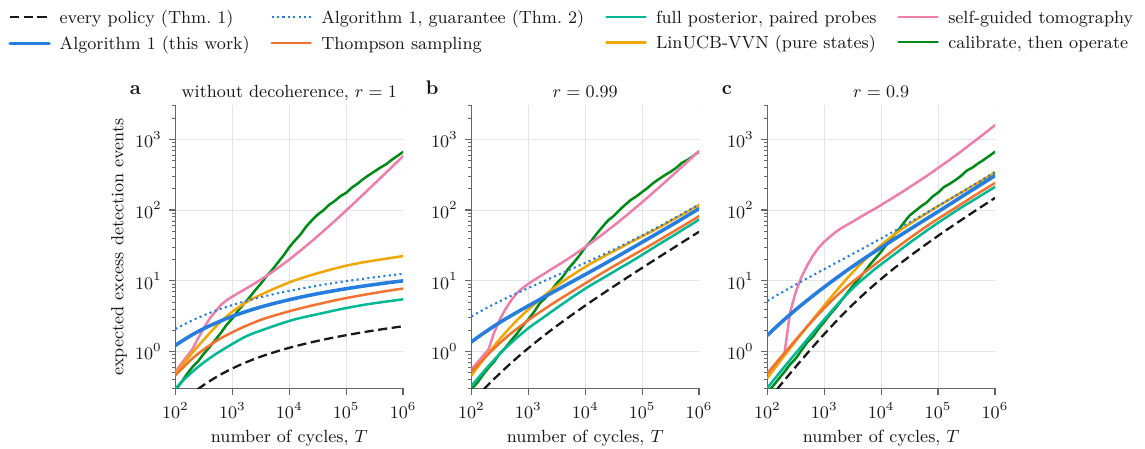}
\caption{Simulations on Ramsey cycles, $\theta$ drawn from the $\cos^2$ prior of half-width $w_0=0.3$: expected number of excess detection events against the number of cycles, on logarithmic axes, \textbf{a} without decoherence, \textbf{b} for $r=0.99$ and \textbf{c} for $r=0.9$. Dashed: the lower bound of Theorem~\ref{thm:cost} at finite $T$ (Appendix~\ref{app:thm1}), valid for every policy; dotted: the guarantee~\eqref{eq:ramseyupper} of Theorem~\ref{thm:controller} for Algorithm~\ref{alg:paired} at every $\theta\in\Theta_0$. The controllers are described in the text; standard errors are below the line widths.}
\label{fig:bench}
\end{figure}

\paragraph{Controllers.}
Algorithm~\ref{alg:paired} is compared with the lower bound of Theorem~\ref{thm:cost}, with its own guarantee~\eqref{eq:ramseyupper}, and with five other controllers that run on the same cycles from the same prior.
\begin{itemize}\setlength{\itemsep}{1pt}
\item \emph{Calibrate, then operate}, the standard practice~\cite{Shulman2014,Berritta2025}: the first $N$ cycles measure the phase at the most informative frame updates $u=\hat\theta_0\pm\pi/2$, each at the regret $r/2$ and with the Fisher information $r^2$, and the remaining cycles apply the posterior mean. The calibration cycles count towards the regret, and $N$ is chosen for each horizon $T$ to minimize the predicted regret $\tfrac12rN+\tfrac14r(T-N)/(J_0+r^2N)$, an advantage that no other controller has; it grows as $\sqrt{T/2}/r$ and is $598$, $602$ and $650$ at $T=10^6$ for $r=1$, $0.99$ and $0.9$.
\item \emph{Self-guided tomography}~\cite{Ferrie2014}: simultaneous-perturbation stochastic approximation~\cite{Spall1992}, which perturbs the frame update in a random direction and moves it along the measured change of the pass rate, with its published single-qubit gains.
\item \emph{LinUCB-VVN}~\cite{Lumbreras2024pure}: the bandit algorithm with polylogarithmic regret for an unknown pure qubit state, restricted to the equator of the Bloch sphere, started from the prior and with its one parameter tuned over seven values between $0.001$ and $1$ for each contrast.
\item \emph{Thompson sampling}~\cite{Thompson1933}: the frame update of each cycle is drawn from the exact posterior of $\theta$.
\item \emph{Full posterior}: the paired probes of Algorithm~\ref{alg:paired}, placed at the posterior mean plus and minus half a posterior standard deviation instead of following its schedule.
\end{itemize}
The last two update the posterior after every cycle, on a grid of 241 points that follows the posterior as it narrows, which Algorithm~\ref{alg:paired} does not, and neither has a guarantee at every $\theta$; a finer or a wider grid changes the mean regret of the full-posterior controller at $T=10^6$ by less than $0.4$ per cent.
Algorithm~\ref{alg:paired} is averaged over 1000 runs, calibrate-then-operate over 4000 runs for each horizon and the other controllers over 400 runs.
Figure~\ref{fig:bench} shows the regret of every controller against $T$, and Table~\ref{tab:bench} lists it at $T=10^4$ and $10^6$.

\begin{table}[t]
\centering\small\setlength{\tabcolsep}{4.5pt}
\begin{tabular}{@{}lcccccc@{}}
\toprule
 & \multicolumn{2}{c}{$r=1$} & \multicolumn{2}{c}{$r=0.99$} & \multicolumn{2}{c}{$r=0.9$}\\
\cmidrule(lr){2-3}\cmidrule(lr){4-5}\cmidrule(lr){6-7}
cycles, $T$ & $10^4$ & $10^6$ & $10^4$ & $10^6$ & $10^4$ & $10^6$\\
\midrule
every policy, prior average (Thm.~\ref{thm:cost}) & $\ge1.13$ & $\ge2.28$ & $\ge4.46$ & $\ge49.3$ & $\ge10.6$ & $\ge148$\\
Algorithm~\ref{alg:paired}, every $\theta$ (Thm.~\ref{thm:controller}) & $\le7.20$ & $\le12.6$ & $\le17.9$ & $\le120$ & $\le39.7$ & $\le344$\\
\midrule
Algorithm~\ref{alg:paired} & $5.40$ & $9.98$ & $12.3$ & $105$ & $29.5$ & $306$\\
Thompson sampling~\cite{Thompson1933} & $3.71$ & $7.76$ & $9.19$ & $82.1$ & $19.9$ & $241$\\
full posterior, paired probes & $2.71$ & $5.47$ & $7.75$ & $73.4$ & $17.1$ & $212$\\
LinUCB-VVN~\cite{Lumbreras2024pure}, tuned & $9.51$ & $22.3$ & $15.7$ & $118$ & $32.0$ & $340$\\
self-guided tomography~\cite{Ferrie2014} & $20.0$ & $579$ & $30.0$ & $683$ & $118$ & $1584$\\
calibrate, then operate & $29.8$ & $663$ & $29.8$ & $670$ & $25.8$ & $666$\\
\bottomrule
\end{tabular}

\caption{Expected number of excess detection events in $T$ Ramsey cycles, averaged over the $\cos^2$ prior of half-width $w_0=0.3$. The first two rows are proved bounds; the others are simulated, with relative standard errors below 5 per cent. The number of detection events of the oracle has standard deviation $\sigma_0\sqrt T=71$ for $r=0.99$ and $218$ for $r=0.9$ at $T=10^6$.}
\label{tab:bench}
\end{table}

\paragraph{Results.}
The simulations agree with the theorems.
No controller has regret below the lower bound of Theorem~\ref{thm:cost} at any $T$, and Algorithm~\ref{alg:paired} stays below its guarantee at every contrast.
Without decoherence its regret grows by $0.99$ per unit of $\ln T$ between $10^4$ and $10^7$ cycles, between the constants $\tfrac14$ and $s^{-2}=1.16$ of~\eqref{eq:closedlim1} and~\eqref{eq:closedlim2}; with decoherence it grows as $\sqrt T$, and at $T=10^6$ it equals $1.48\,\sigma_0\sqrt T$ for $r=0.99$ and $1.41\,\sigma_0\sqrt T$ for $r=0.9$, between the constants $1/\sqrt2=0.71$ of~\eqref{eq:lowersqrt} and $\sqrt2/s=1.53$ of~\eqref{eq:upper}.
For $r=0.99$ its regret is $1.4$ at $T=100$, against $1.2$ without decoherence, but ten times its regret without decoherence at $T=10^6$, as the crossover of the two lower bounds predicts.
At $T=10^6$ the best controller has $2.4$ times the lower bound without decoherence and $1.5$ and $1.4$ times it for $r=0.99$ and $0.9$, so for this prior the optimal regret is at most these multiples of the bound.
For $r=0.99$ the oracle has $5{,}000\pm71$ detection events in $10^6$ cycles; every policy adds at least $49$ on average over the prior, $0.70$ standard deviations of this count, and Algorithm~\ref{alg:paired} adds at most $120$ at every $\theta\in\Theta_0$ and $105\pm1.5$ in simulation; at the worst of thirteen equally spaced phases in $\Theta_0$ its simulated regret exceeds this average by at most eight per cent.
Two thirds of each number is the cumulative excess average gate infidelity of the cycles.

At long horizons the existing methods incur more regret than Algorithm~\ref{alg:paired}.
Calibrating first incurs about $\sqrt{T/2}$ excess detection events at every contrast, $663$ at $T=10^6$ without decoherence, $66$ times as many as Algorithm~\ref{alg:paired}.
A calibration cycle at $\delta=\pi/2$ obtains the largest Fisher information, $\FQ=r^2$, but at the regret $r/2$, whereas by~\eqref{eq:ramseyinfo} a cycle near the target obtains up to $\kappa=r/\sigma_0^2$ per unit of regret, without limit when $\gamma=0$.
With decoherence every method has regret of order $\sqrt T$, and the factor drops to $6.4$ for $r=0.99$ and $2.2$ for $r=0.9$.
Self-guided tomography keeps its probes far from its estimate for too long. With the published gains its regret grows nearly as $T^{0.8}$, to $579$ at $T=10^6$ without decoherence and $1{,}584$ for $r=0.9$; the method was designed to make the final estimate precise and does not account for the cost of its probes.
LinUCB-VVN grows polylogarithmically without decoherence, as its guarantee states, but reaches $22$ at $T=10^6$, $2.2$ times Algorithm~\ref{alg:paired}; with decoherence, where its guarantee does not apply, it grows as $\sqrt T$ and comes within $12$ per cent of Algorithm~\ref{alg:paired}.

Controllers that keep the exact posterior have less regret than Algorithm~\ref{alg:paired}, but no guarantee.
Thompson sampling has about $22$ per cent less regret than Algorithm~\ref{alg:paired} at every contrast, and the full-posterior controller $30$ to $45$ per cent less; for $r=0.99$ they add $82$ and $73$ detection events at $T=10^6$ ($1.16$ and $1.04$ standard deviations).
Without decoherence the regret of the full-posterior controller grows by $0.59$ to $0.62$ per unit of $\ln T$ in each of the last three decades, so that for this prior the optimal leading constant lies between $\tfrac14$ and about $0.6$.
Their regret across runs is skewed; for $r=0.99$, Thompson sampling at $T=10^6$ has median $69$, mean $82$ and 90th percentile $137$, as expected if some runs spend a long time with most of the posterior mass on the wrong side of $\theta$.

At short horizons Algorithm~\ref{alg:paired} has the largest regret.
At $T=100$ it has regret $1.2$, $1.4$ and $1.7$ for $r=1$, $0.99$ and $0.9$, against at most $0.56$ for every other controller, and calibration tuned to the horizon has less regret than Algorithm~\ref{alg:paired} up to about $1{,}100$, $2{,}200$ and $13{,}000$ cycles.
Because its schedule must hold at every $\theta\in\Theta_0$, Algorithm~\ref{alg:paired} starts from the worst-case mean-square error $w_0^2$ and displaces its first probes by the full half-width of $\Theta_0$, nearly three standard deviations of the prior.

\section{Conclusion}\label{sec:conclusion}
We have studied the online control of a quantum plant that decoheres at a rate $\gamma\ge0$ and is observed through detection events, with a regret that counts the failed checks in excess of those of an oracle controller that knows the phase.
The Fisher information that a round obtains about the phase is bounded both by the quantum Fisher information and by a constant multiple of its regret, with a constant that is finite if and only if the plant decoheres.
These two limits give a minimax regret of order $\sigma_0\sqrt T+\log T$ with explicit constants, which a controller that probes in pairs displaced about its estimate attains within constant factors; without decoherence the regret is logarithmic in every dimension.
Open questions include closing the remaining constant factors, a drifting phase and an unknown decoherence rate, and calibration from the syndromes of error-correcting codes, whose checks have memory and pass subspaces of rank greater than one.



\section*{Acknowledgements}
Large language models (LLMs), including Claude and ChatGPT, were used for language editing, proof assistance, preparing examples, and formatting the \LaTeX{} source.
The authors reviewed and edited all content and take full responsibility for the paper.

\bibliographystyle{quantum}
\bibliography{refs}

\clearpage
\appendix
\setcounter{table}{0}\renewcommand{\thetable}{A\arabic{table}}\renewcommand{\theHtable}{A\arabic{table}}
\setcounter{figure}{0}\renewcommand{\thefigure}{A\arabic{figure}}\renewcommand{\theHfigure}{A\arabic{figure}}

\section{Constants}\label{app:constants}
Table~\ref{tab:constants} collects the constants of the paper.
Without decoherence, $\gamma=0$, they reduce to $r=1$, $\varepsilon=p_0=\sigma_0=0$, $\abar=\DG^2$, $\FQ=F_0=4\DG^2$, $\beta=1$ and $\kappa=\infty$.
The constant $\vartheta$ is defined with $\tilde \sG=\sG-\langle \sG\rangle$ and expectations in $\ket{\psi_0}$.
It vanishes exactly when $\tilde \sG^2\ket{\psi_0}$ is proportional to $\ket{\psi_0}$, which for a qubit means a balanced superposition of the two eigenstates of $\sG$.

\begin{table}[!ht]
\centering\small
\renewcommand{\arraystretch}{1.22}
\begin{tabular}{@{}llll@{}}
\toprule
symbol & definition & Ramsey cycle & meaning\\
\midrule
$r$ & $e^{-\gamma\tau}$ & $e^{-\gamma\tau}$ & contrast; $r=1$ exactly when $\gamma=0$\\
$\varepsilon$ & $(1-r)/d$ & $\tfrac12(1-r)$ & smallest eigenvalue of $\brho_\theta$; the largest is $r+\varepsilon$\\
$p_0$ & $(d-1)\,\varepsilon$ & $\tfrac12(1-r)$ & failure probability of the oracle policy\\
$\sigma_0^2$ & $p_0(1-p_0)$ & $\tfrac14(1-r^2)$ & variance of the check under the oracle policy\\
$\DG^2$ & $\langle\tilde \sG^2\rangle$ & $\tfrac14$ & variance of $\sG$ in $\ket{\psi_0}$\\
$\abar$ & $r\DG^2$ & $r/4$ & half the curvature of the loss, $L''(0)=2\abar$\\
$F_0$ & $4\DG^2$ & $1$ & quantum Fisher information of $\sPsi(\theta)$\\
$\FQ$ & $4\DG^2r^2/(r+2\varepsilon)$ & $r^2$ & quantum Fisher information of $\brho_\theta$ (Lemma~\ref{lem:info})\\
$\kappa$ & $4\DG^2r(r+2\varepsilon)/(\varepsilon(r+\varepsilon))$ & $r/\sigma_0^2$ & supremum of $I(\theta)/R(\theta)$ (Lemma~\ref{lem:info})\\
$h$ & $r+2\varepsilon$ & $1$ & weight of $\brho_\theta$ in the plane of $\psi$ and $\psp$\\
$\vartheta$ & $\sqrt{\langle\tilde \sG^4\rangle-\DG^4}\,/\DG^2$ & $0$ & zero for a balanced superposition of two eigenvectors\\
$\astar$ & $\abar/(1+\vartheta)^2$ & $r/4$ & constant of Lemma~\ref{lem:vt}\\
$J_0$ & $\int\varpi'^2/\varpi$ & $\pi^2/w_0^2$ ($\cos^2$ prior) & Fisher information of the prior\\
$\beta$ & $\max\{1-2p_0,0\}$ & $r$ & enters the second moment of $x_j$ (Appendix~\ref{app:thm2})\\
$\Lambda_{\sG}$ & see Section~\ref{sec:controller} & $1$ & largest eigenvalue gap of $\sG$ on the support of $\ket{\psi_0}$\\
$s$ & $\sinc(\Lambda_{\sG}w_0)\sinc(2\Lambda_{\sG}w_0)$ & $\sinc(w_0)\sinc(2w_0)$ & curvature constant of Algorithm~\ref{alg:paired}\\
\bottomrule
\end{tabular}
\caption{Constants. The third column is for the Ramsey cycle, $\sG=\sZ/2$ and $\ket{\psi_0}=\ket+$.}
\label{tab:constants}
\end{table}

\section{Proof of Lemma~\texorpdfstring{\ref{lem:info}}{1}}\label{app:lem1}
Fix $\theta$, write $\psi$ for the unit vector with $\sPsi(\theta)=\ket\psi\!\bra\psi$, and let $\tilde \sG\eqdef \sG-\bra\psi \sG\ket\psi$ and $\ket{\psp}\eqdef-(i/\DG)\,\tilde \sG\ket\psi$.
Because $\bra\psi\tilde \sG\ket\psi=0$ and $\|\tilde \sG\ket\psi\|=\DG$, the vector $\psp$ is a unit vector orthogonal to $\psi$; the mean and the variance of $\sG$ in $\psi$ do not depend on $\theta$.
Since $\partial_\theta\sPsi=-i[\sG,\sPsi]=-i[\tilde \sG,\sPsi]$,
\begin{equation}\label{eq:V}
  \partial_\theta\sPsi(\theta)=\DG\bigl(\ket{\psp}\!\bra\psi+\ket\psi\!\bra{\psp}\bigr),
\end{equation}
so that $\psp$ is the direction in which the parameter moves the state.

We first view the round as a measurement.
By Section~\ref{sec:records}, the record $z$ has probability $p_z\eqdef p(z|\theta)=\tr(\sPi_z\brho_\theta)$ for a POVM $\{\sPi_z\}$ whose pass elements sum to $\hat{\sS}$, and $\tr\hat{\sS}=1$ by~\eqref{eq:trS}.
This is the only place where admissibility is used.
Since $\brho_\theta=r\sPsi(\theta)+\varepsilon\id$, the round passes with probability $\tr(\hat{\sS}\brho_\theta)=r\bra\psi\hat{\sS}\ket\psi+\varepsilon$, and $1-p_0=r+\varepsilon$, so that by~\eqref{eq:Rround}
\begin{equation}\label{eq:Ruse}
  R(\theta)=r\bigl(1-\bra\psi\hat{\sS}\ket\psi\bigr),
\end{equation}
and $0\le R(\theta)\le r$ because $0\preceq\hat{\sS}\preceq\id$; this is (a).
We write $x\eqdef R(\theta)/r$.

Next, we compare the weights of the effects.
For every record, $a_z=\bra\psi\sPi_z\ket\psi$ and $b_z=\bra{\psp}\sPi_z\ket{\psp}$ are the weights of Section~\ref{sec:info}, and $a_z+b_z\le\tr\sPi_z$ because $\psi\perp\psp$ and $\sPi_z\succeq0$, with equality if $d=2$.
Completeness of the POVM, $\tr\hat{\sS}=1$ and \eqref{eq:Ruse} give $\sum_za_z=1$, $\sum_{z\ \mathrm{pass}}\tr\sPi_z=\tr\hat{\sS}=1$ and $\sum_{z\ \mathrm{pass}}a_z=\bra\psi\hat{\sS}\ket\psi=1-x$.
Therefore the fail records have total weight $\sum_{z\ \mathrm{fail}}a_z=x$ on $\psi$, and the pass records have total weight
\begin{equation}\label{eq:groupsB}
  b_{\mathrm{pass}}\eqdef\sum_{z\ \mathrm{pass}}b_z\ \le\ \sum_{z\ \mathrm{pass}}\bigl(\tr\sPi_z-a_z\bigr)=1-(1-x)=x
\end{equation}
on $\psp$.

We then bound the information of a single record.
The record $z$ has probability $p_z=\varepsilon\tr\sPi_z+r\,a_z$, and by \eqref{eq:V} its derivative is $\partial_\theta p_z=r\tr(\sPi_z\,\partial_\theta\sPsi)=2r\DG\,\operatorname{Re}\bra{\psp}\sPi_z\ket\psi$.
The Cauchy--Schwarz inequality for the positive semidefinite form $\bra\cdot\sPi_z\ket\cdot$ gives $|\bra{\psp}\sPi_z\ket\psi|^2\le a_zb_z$, and hence
\begin{equation}\label{eq:sharpRob}
  (\partial_\theta p_z)^2\ \le\ 4r^2\DG^2\,a_zb_z ,
\end{equation}
which is \eqref{eq:record}, an uncertainty relation in which the variance of the effect is replaced by the product of its weights on the state and on the direction in which the parameter moves the state.
Using $\tr\sPi_z\ge a_z+b_z$ in $p_z$ gives $p_z\ge(r+\varepsilon)\,a_z+\varepsilon\,b_z$.

These bounds give (c).
If $\varepsilon=0$, then $\kappa=\infty$ and there is nothing to prove, so let $\varepsilon>0$.
A record with $p_z>0$ and $a_zb_z=0$ has $\partial_\theta p_z=0$ by~\eqref{eq:sharpRob} and contributes nothing to~\eqref{eq:info}.
For every other record, \eqref{eq:sharpRob} and this lower bound on $p_z$ give, after dropping one of the two terms of the denominator,
\begin{equation*}
  \frac{(\partial_\theta p_z)^2}{p_z}\ \le\ \frac{4r^2\DG^2\,a_zb_z}{(r+\varepsilon)\,a_z+\varepsilon\,b_z}\ \le\ 4r^2\DG^2\min\Bigl\{\frac{b_z}{r+\varepsilon},\,\frac{a_z}{\varepsilon}\Bigr\}.
\end{equation*}
We use the first term of the minimum for the pass records and the second for the fail records. With the two total weights above and $R(\theta)=rx$,
\begin{equation*}
  I(\theta)\ \le\ 4r^2\DG^2\Bigl(\frac{b_{\mathrm{pass}}}{r+\varepsilon}+\frac{x}{\varepsilon}\Bigr)\ \le\ 4r^2\DG^2\,x\,\frac{r+2\varepsilon}{\varepsilon\,(r+\varepsilon)}=\kappa R(\theta) ,
\end{equation*}
which is (c).
Without decoherence a round of zero regret has zero Fisher information.
If $\varepsilon=0$ and $R(\theta)=0$, then the fail records have total weight $x=0$ on $\psi$, so that every fail record has probability $p_z=r\,a_z=0$, while $b_{\mathrm{pass}}\le x=0$ by~\eqref{eq:groupsB}, so that every pass record has $b_z=0$ and $\partial_\theta p_z=0$ by~\eqref{eq:sharpRob}; hence $I(\theta)=0$.

It remains to prove (b) and the sharpness of both bounds.
The record is the outcome of a POVM on $\brho_\theta$, so its Fisher information is at most the quantum Fisher information of the states $\brho_\theta$, by the Braunstein--Caves inequality~\cite{BraunsteinCaves1994}; this is (b), once $\FQ$ is computed.
The eigenvalues of $\brho_\theta=r\sPsi(\theta)+\varepsilon\id$ are $r+\varepsilon$, on $\psi$, and $\varepsilon$, on the orthogonal complement of $\psi$.
In an eigenbasis $\{\ket k\}$ of $\brho_\theta$ that contains $\psi$ and $\psp$, with eigenvalues $\nu_k$, the only non-zero matrix elements of $\partial_\theta\brho_\theta=r\,\partial_\theta\sPsi$ are $\bra\psi\partial_\theta\brho_\theta\ket{\psp}=\bra{\psp}\partial_\theta\brho_\theta\ket\psi=r\DG$, by~\eqref{eq:V}.
The quantum Fisher information $2\sum_{k,l}|\bra k\partial_\theta\brho_\theta\ket l|^2/(\nu_k+\nu_l)$, summed over the pairs with $\nu_k+\nu_l>0$~\cite{BraunsteinCaves1994}, is therefore $\FQ=2\cdot2r^2\DG^2/(r+2\varepsilon)$, which is~\eqref{eq:FQ}; it is at most $F_0=4\DG^2$ because $r^2\le r+2\varepsilon$.

Finally, for the sharpness, let $0<x<1$ and $\sin^2\alpha=x$, put $\ket{\chi_1}\eqdef\cos\alpha\ket\psi+\sin\alpha\ket{\psp}$ and $\ket{\chi_2}\eqdef-\sin\alpha\ket\psi+\cos\alpha\ket{\psp}$, complete them to an orthonormal basis $\chi_1,\chi_2,\dots,\chi_d$, and let $\sU$ be a unitary with $\sU\chi_1=\psi_0$.
The instrument applies $\sU$ and then the L\"uders measurement in the basis $\{\sU\chi_k\}$.
It is admissible, because a unitary followed by a projective measurement has a unital average channel, and the check that follows passes exactly on the first outcome; this is the check with its fail outcome resolved in the basis $\sU\chi_2,\dots,\sU\chi_d$.
The effects are the projectors onto the $\chi_k$, with weights $(a_1,b_1)=(1-x,x)$, $(a_2,b_2)=(x,1-x)$ and $(a_k,b_k)=(0,0)$ for $k\ge3$, and \eqref{eq:sharpRob} holds with equality because the coefficients of $\chi_1$ and $\chi_2$ in $\psi$ and $\psp$ are real. Hence $R(\theta)=rx$ and
\begin{equation*}
  I=4r^2\DG^2\,x(1-x)\Bigl[\frac1{\varepsilon+r(1-x)}+\frac1{\varepsilon+rx}\Bigr].
\end{equation*}
At $x=\tfrac12$ this is $4r^2\DG^2/(r+2\varepsilon)=\FQ$, with $R(\theta)=r/2$.
If $\varepsilon>0$, then $I(\theta)/R(\theta)\to4r\DG^2\bigl(1/(r+\varepsilon)+1/\varepsilon\bigr)=\kappa$ as $x\to0$.
If $\varepsilon=0$, then $r=1$ and $I(\theta)=4\DG^2=F_0$ for every $0<x<1$. \qed

\section{Proof of Lemma~\texorpdfstring{\ref{lem:vt}}{2}}\label{app:lem2}
We prove the following sharper form.

\begin{lemmaprime}
Let $\varpi$, $\mathbf z$ and $\cJ$ be as in Lemma~\ref{lem:vt}.
Consider an admissible round whose instrument is chosen as a function of $\mathbf z$, and let $\bar x\eqdef\E R/r$ be its expected regret in units of $r$. Then
\begin{equation}\label{eq:vtlemma}
  \DG^2\bigl(1-2\bar x-\vartheta\sqrt{\bar x}\bigr)_+^2\ \le\ \bar x\,\cJ .
\end{equation}
Consequently
\begin{equation}\label{eq:vtcons}
  \E R\ \ge\ \frac{\astar}{\cJ+F_0},
\end{equation}
and, for every $\eta\in(0,1)$,
\begin{equation}\label{eq:vtcons2}
  \E R\ \ge\ \frac{(1-\eta)^2\,\abar}{\cJ+F_\eta},
\end{equation}
where $F_\eta\eqdef\DG^2(1-\eta)^2(2+\vartheta)^2/\eta^2$.
\end{lemmaprime}

\begin{proof}
By~\eqref{eq:Shat}, \eqref{eq:trS} and~\eqref{eq:Ruse}, the round is summarized by a density operator $\hat{\sS}=\hat{\sS}(\mathbf z)$ that does not depend on $\theta$, and its regret is $R=r\,\hat x$ with $\hat x\eqdef1-\tr(\hat{\sS}\,\sPsi(\theta))$.
We take $\partial_\theta\hat x$ as the test function and $\dot\ell\eqdef\partial_\theta\ln(f\varpi)$ as the score, for which $\E\,\dot\ell^2=\cJ$ because the probabilities of the record sum to one.
Since $\partial_\theta^2\sPsi=-[\sG,[\sG,\sPsi]]$, integration by parts in $\theta$, without boundary terms because $\varpi$ vanishes at infinity, gives
\begin{equation}\label{eq:AB}
  -\E\bigl[\dot\ell\,\partial_\theta\hat x\bigr]=\E\bigl[\partial_\theta^2\hat x\bigr]=\E\,\tr\bigl([\sG,[\sG,\sPsi(\theta)]]\,\hat{\sS}\bigr),
\end{equation}
and the Cauchy--Schwarz inequality gives
\begin{equation}\label{eq:CS}
  \Bigl(\E\,\tr\bigl([\sG,[\sG,\sPsi(\theta)]]\,\hat{\sS}\bigr)\Bigr)^2\ \le\ \cJ\;\E\bigl(\partial_\theta\hat x\bigr)^2 .
\end{equation}
It remains to bound the two expectations in terms of $\bar x$.

Fix $\theta$, and let $\psi$, $\psp$ and $\tilde\sG$ be as in Appendix~\ref{app:lem1}.
As $\hat{\sS}$ is positive with unit trace and $\bra\psi\hat{\sS}\ket\psi=1-\hat x$, its weight on every unit vector orthogonal to $\psi$ is at most $\hat x$, and its matrix elements between $\psi$ and such a vector are at most $\sqrt{(1-\hat x)\,\hat x}$ in modulus.
By~\eqref{eq:V}, $\partial_\theta\hat x=-2\DG\,\operatorname{Re}\bra\psi\hat{\sS}\ket{\psp}$, and therefore
\begin{equation*}
  \bigl(\partial_\theta\hat x\bigr)^2\ \le\ 4\DG^2\,\hat x .
\end{equation*}
For the curvature term, write $\tilde\sG^2\ket\psi=\DG^2\ket\psi+\ket\zeta$, with $\zeta\perp\psi$ and $\|\zeta\|=\vartheta\DG^2$.
Expanding the double commutator with $\tilde\sG\sPsi\tilde\sG=\DG^2\ket{\psp}\!\bra{\psp}$ and using the same two bounds gives
\begin{equation*}
  \tr\bigl([\sG,[\sG,\sPsi]]\,\hat{\sS}\bigr)=2\DG^2(1-\hat x)+2\operatorname{Re}\bra\psi\hat{\sS}\ket\zeta-2\DG^2\bra{\psp}\hat{\sS}\ket{\psp}\ \ge\ 2\DG^2\bigl(1-2\hat x-\vartheta\sqrt{\hat x}\bigr).
\end{equation*}
Taking expectations, with $\E\,\hat x=\bar x$ and $\E\sqrt{\hat x}\le\sqrt{\bar x}$, and inserting both bounds into~\eqref{eq:CS} gives~\eqref{eq:vtlemma} when $1-2\bar x-\vartheta\sqrt{\bar x}\ge0$; otherwise~\eqref{eq:vtlemma} holds trivially.

The two consequences follow by elementary algebra.
If $2\bar x+\vartheta\sqrt{\bar x}\ge1$, then $\bar x\ge1/\bigl(4(1+\vartheta)^2\bigr)$, which implies~\eqref{eq:vtcons} because $\cJ+F_0\ge4\DG^2$.
Otherwise $(1-y)^2\ge1-2y$, with $y=2\bar x+\vartheta\sqrt{\bar x}$, turns~\eqref{eq:vtlemma} into a quadratic inequality in $\sqrt{\bar x}$ whose solution satisfies
\begin{equation*}
  \sqrt{\bar x}\ \ge\ \frac{\DG}{(1+\vartheta)\sqrt{\cJ+F_0}},
\end{equation*}
which is again~\eqref{eq:vtcons}, since $\E R=r\,\bar x$ and $\astar=r\DG^2/(1+\vartheta)^2$.
For~\eqref{eq:vtcons2}, either $\bar x\ge\eta^2/(2+\vartheta)^2$, which gives $\E R\ge(1-\eta)^2\abar/F_\eta$, or $2\bar x+\vartheta\sqrt{\bar x}<\eta$, in which case~\eqref{eq:vtlemma} gives $\E R\ge(1-\eta)^2\abar/\cJ$; both imply~\eqref{eq:vtcons2}. \qedhere
\end{proof}

For the Ramsey cycle and unitary rounds, \eqref{eq:vtlemma} is a Bayesian Cram\'er--Rao bound of the cyclic kind used for periodic parameters~\cite{Nitzan2013}; Lemma~2$'$ extends it to every admissible round in every dimension, with the sharp local constant.

\section{Proof of Theorem~\texorpdfstring{\ref{thm:cost}}{1}}\label{app:thm1}
The proof combines the lower bound of Lemma~2$'$ on the regret of a single round with the two limits that Lemma~\ref{lem:info} places on the growth of the Bayesian Fisher information.
We first prove bounds that hold at every horizon $T$ and then let $T\to\infty$.
Throughout, $N_t\eqdef\E\,\Reg_t$ is the expected regret of the first $t$ rounds, with $N_0=0$.
We show that, for every $\gamma\ge0$,
\begin{align}
  \cJ_{T+1}+F_0&\ \le\ (J_0+F_0)\,e^{F_0N_T/\astar},\label{eq:closedT}\\
  N_T&\ \ge\ \frac{\astar}{\FQ}\,\ln\Bigl(1+\frac{\FQ T}{J_0+F_0}\Bigr),\label{eq:closedT2}
\end{align}
and that, for $\gamma>0$,
\begin{align}
  \cJ_{T+1}&\ \le\ J_0+\kappa N_T,\label{eq:openT}\\
  N_T&\ \ge\ \frac{\sqrt{(J_0+F_0)^2+2\astar\kappa T}-(J_0+F_0)}{\kappa}.\label{eq:openT2}
\end{align}
In each pair, the first bound limits the information that the records can contain after a given expected regret, and the second is the lower bound on the regret that follows.
The dashed lines of Fig.~\ref{fig:bench} are the larger of~\eqref{eq:closedT2} and~\eqref{eq:openT2}.

We begin with the regret of a single round.
Let $\mathbf z=(z_1,\dots,z_{t-1})$ be the records of the rounds before round $t$.
Their probabilities are polynomials in the matrix elements of $\brho_\theta$, hence smooth in $\theta$.
Round $t'$ is chosen as a function of $z_1,\dots,z_{t'-1}$, so the scores of successive rounds are uncorrelated and
\begin{equation*}
  \E\bigl[(\partial_\theta\ln f(\mathbf z|\theta))^2\bigr]=\sum_{t'<t}\E\,I_{t'},
\end{equation*}
where $I_{t'}$ is the Fisher information of round $t'$ at the true $\theta$, given the instrument that the policy chooses; the random variable $\xi$ of the policy is handled by conditioning on it.
The Bayesian Fisher information of $\mathbf z$ is therefore $\cJ_t$, and Lemma~2$'$ gives, for every $t\ge1$ and every $\eta\in(0,1)$,
\begin{align}
  \E R_t&\ \ge\ \frac{\astar}{\cJ_t+F_0},\label{eq:recursion0}\\
  \E R_t&\ \ge\ \frac{(1-\eta)^2\abar}{\cJ_t+F_\eta}.\label{eq:recursion1}
\end{align}
We use~\eqref{eq:recursion0} for the bounds at finite $T$ and~\eqref{eq:recursion1}, whose constant is $\abar$ instead of $\astar$ in the limit $\eta\to0$, for the limits.

The logarithmic bounds~\eqref{eq:closedT} and~\eqref{eq:closedT2} use only part (b) of Lemma~\ref{lem:info}, which holds for every $\gamma\ge0$.
It gives $\cJ_{t+1}-\cJ_t=\E\,I_t\le\FQ$, and hence $\cJ_t\le J_0+\FQ\,(t-1)$.
Inserting this into~\eqref{eq:recursion0} and comparing the sum with an integral,
\begin{align*}
  N_T=\sum_{t=1}^T\E R_t
  &\ \ge\ \sum_{t=1}^T\frac{\astar}{J_0+F_0+\FQ\,(t-1)}\\
  &\ \ge\ \int_0^T\frac{\astar\,dt}{J_0+F_0+\FQ\,t}\ =\ \frac{\astar}{\FQ}\,\ln\Bigl(1+\frac{\FQ T}{J_0+F_0}\Bigr),
\end{align*}
which is~\eqref{eq:closedT2}.
Its constant $\astar/\FQ=(r+2\varepsilon)/\bigl(4r(1+\vartheta)^2\bigr)$ is smallest, $1/\bigl(4(1+\vartheta)^2\bigr)$, when $\gamma=0$.
For~\eqref{eq:closedT}, we use instead $\cJ_{t+1}-\cJ_t\le\FQ\le F_0$ and the inequality $y\ge\ln(1+y)$ for $y\ge0$, which give
\begin{equation*}
  \E R_t\ \ge\ \frac{\astar}{F_0}\cdot\frac{\cJ_{t+1}-\cJ_t}{\cJ_t+F_0}\ \ge\ \frac{\astar}{F_0}\,\ln\frac{\cJ_{t+1}+F_0}{\cJ_t+F_0}.
\end{equation*}
The sum over $t\le T$ telescopes, and since $\cJ_1=J_0$ it gives $N_T\ge(\astar/F_0)\ln\bigl((\cJ_{T+1}+F_0)/(J_0+F_0)\bigr)$, which is~\eqref{eq:closedT}.

The square-root bounds~\eqref{eq:openT} and~\eqref{eq:openT2} use part (c) of Lemma~\ref{lem:info}, so let $\gamma>0$.
Applied to the round chosen at time $t$, it gives $I_t\le\kappa R_t$.
Taking expectations and summing over the first $t$ rounds gives $\cJ_{t+1}\le J_0+\kappa N_t$, which is~\eqref{eq:openT} for $t=T$, and with~\eqref{eq:recursion0} it gives
\begin{equation*}
  N_t-N_{t-1}=\E R_t\ \ge\ \frac{\astar}{J_0+F_0+\kappa N_{t-1}} .
\end{equation*}
The function $q(N)\eqdef(J_0+F_0)N+\tfrac12\kappa N^2$ is convex with $q'(N)=J_0+F_0+\kappa N$, so that
\begin{equation*}
  q(N_t)-q(N_{t-1})\ \ge\ q'(N_{t-1})\,(N_t-N_{t-1})\ \ge\ \astar .
\end{equation*}
Summing over $t\le T$ gives $q(N_T)\ge\astar T$, a quadratic inequality in $N_T$ whose solution is~\eqref{eq:openT2}.

It remains to pass to the limits.
Repeating the two arguments with~\eqref{eq:recursion1} in place of~\eqref{eq:recursion0} replaces $\astar$ by $(1-\eta)^2\abar$ and $F_0$ by $F_\eta$, and gives, for every $\eta\in(0,1)$,
\begin{align*}
  N_T&\ \ge\ \frac{(1-\eta)^2\abar}{\FQ}\,\ln\Bigl(1+\frac{\FQ T}{J_0+F_\eta}\Bigr),\\
  N_T&\ \ge\ \frac{\sqrt{(J_0+F_\eta)^2+2(1-\eta)^2\abar\kappa T}-(J_0+F_\eta)}{\kappa}\qquad\text{if }\gamma>0.
\end{align*}
Dividing by $\ln T$ and by $\sqrt T$ and letting $T\to\infty$ gives
\begin{equation*}
  \liminf_{T\to\infty}\frac{N_T}{\ln T}\ \ge\ \frac{(1-\eta)^2\abar}{\FQ},\qquad
  \liminf_{T\to\infty}\frac{N_T}{\sqrt T}\ \ge\ (1-\eta)\sqrt{\frac{2\abar}{\kappa}},
\end{equation*}
and letting $\eta\to0$ gives~\eqref{eq:lowerlog} and~\eqref{eq:lowersqrt}.
The constant of~\eqref{eq:lowerlog} is $\tfrac14$ when $\gamma=0$, and that of~\eqref{eq:lowersqrt} follows from
\begin{equation*}
  \frac{2\abar}{\kappa}=\frac{2r\DG^2\cdot\varepsilon(r+\varepsilon)}{4\DG^2r(r+2\varepsilon)}=\frac{\varepsilon(r+\varepsilon)}{2(r+2\varepsilon)},
\end{equation*}
which equals $\sigma_0^2/2$ for $d=2$, where $r+2\varepsilon=1$ and $\varepsilon(r+\varepsilon)=\sigma_0^2$.
The bounds at finite $T$ depend on $\vartheta$ through $\astar$, but the limits do not.
All the bounds hold uniformly over policies, so the limits also hold for policies that depend on the horizon.

Finally, for the minimax statement, take as prior the density $\varpi(\theta)=w_0^{-1}\cos^2\bigl(\pi(\theta-\hat\theta_0)/(2w_0)\bigr)$ on $\Theta_0$, with $\varpi(\theta)=0$ elsewhere.
It satisfies Assumption~\ref{ass:prior} with $J_0=\pi^2/w_0^2$, and the maximum of $\E_\theta\Reg_T$ over $\Theta_0$ is at least its average under this prior. \qed

\section{Proof of Theorem~\texorpdfstring{\ref{thm:controller}}{2}}\label{app:thm2}
The proof follows the error of the estimate through one pair of rounds, shows by induction that the schedule $m_j$ of Algorithm~\ref{alg:paired} bounds its mean square, and then adds up the regret of the pairs.
We begin with two properties of the excess failure probability $g$ of a unitary round.

Let $\lambda_k$ be the eigenvalues of $\sG$, $p_k$ the weights of $\ket{\psi_0}$ on the corresponding eigenspaces, and $\lambda_{kl}=\lambda_k-\lambda_l$. Then
\begin{equation*}
  \bigl|\bra{\psi_0}e^{-i\delta\sG}\ket{\psi_0}\bigr|^2=\Bigl|\sum_kp_k\,e^{-i\lambda_k\delta}\Bigr|^2=\sum_{k,l}p_kp_l\cos(\lambda_{kl}\delta),
\end{equation*}
and since $\sum_{k,l}p_kp_l=1$,
\begin{equation}\label{eq:gspec}
  g(\delta)=2r\sum_{k<l}p_kp_l\bigl(1-\cos(\lambda_{kl}\delta)\bigr).
\end{equation}
The weights also satisfy $\sum_{k<l}p_kp_l\lambda_{kl}^2=\DG^2$.
Hence $g$ is even and non-negative, $g''(0)=2r\DG^2=2\abar$, and, since $1-\cos y\le y^2/2$ for every real $y$,
\begin{equation}\label{eq:gquad}
  g(\delta)\ \le\ \abar\,\delta^2\qquad\text{for all }\delta .
\end{equation}

Now consider pair $j$ of Algorithm~\ref{alg:paired}, and let $e_j\eqdef\theta-\mu_j$ be the error of the estimate before it.
Since $\theta$ and $\mu_j$ lie in $\Theta_0$, $|e_j|\le2w_0$, and since $m_j$ does not increase, as shown below, $w_j=\sqrt{m_j}\le w_0$.
Write $g_\pm\eqdef g(e_j\mp w_j)$.
Given $\mu_j$, the flags $b_j^\pm$ are independent Bernoulli variables with parameters $p_0+g_\pm$, so their difference $x_j\eqdef b_j^--b_j^+$ has conditional mean $g_--g_+=\Delta_{w_j}g(e_j)$, where, by~\eqref{eq:gspec},
\begin{equation*}
  \Delta_wg(e)\eqdef g(e+w)-g(e-w)=4r\sum_{k<l}p_kp_l\,\sin(\lambda_{kl}e)\,\sin(\lambda_{kl}w).
\end{equation*}
Only pairs with $p_kp_l>0$ contribute, and for them $|\lambda_{kl}|\le\Lambda_{\sG}$.
Each term equals $\lambda_{kl}^2\,e\,w\,\sinc(\lambda_{kl}e)\sinc(\lambda_{kl}w)$, and for $|e|\le2w_0$ and $0<w\le w_0$ the arguments of the $\sinc$ factors are at most $2\Lambda_{\sG}w_0<\pi$ in modulus.
As $\sinc$ is even, positive and decreasing on $[0,\pi)$, the product of the two factors lies between $s=\sinc(\Lambda_{\sG}w_0)\sinc(2\Lambda_{\sG}w_0)$ and $1$.
With $\sum_{k<l}p_kp_l\lambda_{kl}^2=\DG^2$ and $\abar=r\DG^2$, this gives
\begin{equation}\label{eq:sector}
  4\abar\,s\,w\,e^2\ \le\ e\,\Delta_wg(e)\ \le\ 4\abar\,w\,e^2\qquad\text{for }|e|\le2w_0\text{ and }0<w\le w_0 .
\end{equation}
For the Ramsey cycle, $\Delta_wg(e)=r\sin e\,\sin w$.
The second moment of $x_j$ is the probability that the two flags differ,
\begin{align*}
  \E\bigl[x_j^2\,\big|\,\mu_j\bigr]&=(p_0+g_+)(1-p_0-g_-)+(p_0+g_-)(1-p_0-g_+)\\
  &=2\sigma_0^2+(1-2p_0)(g_++g_-)-2g_+g_- .
\end{align*}
If $1-2p_0\ge0$, then $1-2p_0=\beta$, and~\eqref{eq:gquad} gives $g_++g_-\le2\abar(e_j^2+w_j^2)$; if $1-2p_0<0$, the terms after $2\sigma_0^2$ are not positive and $\beta=0$.
In both cases
\begin{equation}\label{eq:varX}
  \E\bigl[x_j^2\,\big|\,\mu_j\bigr]\ \le\ 2\sigma_0^2+2\abar\beta\,\bigl(e_j^2+w_j^2\bigr).
\end{equation}

These two moments bound the error after the pair.
The update moves the estimate by $\eta_jx_j$ and then projects it onto $\Theta_0$, which contains $\theta$, so that the projection does not increase the distance to $\theta$ and $e_{j+1}^2\le(e_j-\eta_jx_j)^2$.
Taking conditional expectations and using~\eqref{eq:sector}, \eqref{eq:varX} and $w_j^2=m_j$,
\begin{align}
  \E\bigl[e_{j+1}^2\,\big|\,\mu_j\bigr]
  &\ \le\ e_j^2-2\eta_j\,e_j\,\Delta_{w_j}g(e_j)+\eta_j^2\,\E\bigl[x_j^2\,\big|\,\mu_j\bigr]\notag\\
  &\ \le\ c_j\,e_j^2+2\eta_j^2\bigl(\sigma_0^2+\abar\beta m_j\bigr),\label{eq:onestep}
\end{align}
where $c_j\eqdef1-8\abar s\sqrt{m_j}\,\eta_j+2\abar\beta\eta_j^2$.

We next show that the gain of Algorithm~\ref{alg:paired} keeps $c_j$ non-negative.
With $\zeta_j\eqdef8\abar^2s^2m_j^2/(\sigma_0^2+2\abar\beta m_j)$, the gain and the schedule satisfy
\begin{equation*}
  \eta_j=\frac{2\abar s\,m_j^{3/2}}{\sigma_0^2+2\abar\beta m_j},\qquad 8\abar s\sqrt{m_j}\,\eta_j=2\zeta_j,\qquad m_{j+1}=m_j(1-\zeta_j).
\end{equation*}
We claim that $\zeta_j\le\tfrac12$, whence $c_j\ge1-2\zeta_j\ge0$ and the sequence $m_j$ is positive and non-increasing.
The map $m\mapsto m^2/(\sigma_0^2+2\abar\beta m)$ is increasing, $m_j\le w_0^2$ by induction on $j$, and $s\le1$, so it suffices that
\begin{equation*}
  4k_0^2\ \le\ \sigma_0^2+\beta k_0,\qquad k_0\eqdef2\abar w_0^2 .
\end{equation*}
The variance of a quantity confined to an interval of length $\Lambda_{\sG}$ is at most $\Lambda_{\sG}^2/4$, so $k_0=2r\DG^2w_0^2\le\tfrac12r\Lambda_{\sG}^2w_0^2\le0.18\,r$, since $\Lambda_{\sG}w_0\le\tfrac35$.
If $\beta\ge4k_0$, the claim holds.
Otherwise $1-2p_0\le\beta<4k_0$, and since $1-2p_0=r-(d-2)\varepsilon$, we have $(d-2)\varepsilon>r-4k_0\ge0.28\,r$; hence $\sigma_0^2=(d-1)\varepsilon(r+\varepsilon)>0.28\,r^2>4k_0^2$, and the claim holds as well.

We can now show by induction that $\E\,e_j^2\le m_j$ for every $j$.
For $j=1$ this holds because $|e_1|\le w_0$ and $m_1=w_0^2$.
If it holds for $j$, taking expectations in~\eqref{eq:onestep} and using $c_j\ge0$ gives
\begin{align*}
  \E\,e_{j+1}^2&\ \le\ c_jm_j+2\eta_j^2\bigl(\sigma_0^2+\abar\beta m_j\bigr)\\
  &\ =\ m_j-8\abar s\,m_j^{3/2}\eta_j+2\bigl(\sigma_0^2+2\abar\beta m_j\bigr)\eta_j^2\\
  &\ =\ m_j-\frac{8\abar^2s^2m_j^3}{\sigma_0^2+2\abar\beta m_j}\ =\ m_{j+1},
\end{align*}
where the last line holds because $\eta_j$ minimizes the quadratic in $\eta_j$ on the second line.

It remains to bound the schedule from below.
Let $\omega_j\eqdef1/m_j$ be the precision that the schedule guarantees before pair $j$.
From $m_{j+1}=m_j(1-\zeta_j)$ and $1/(1-\zeta)\ge1+\zeta$ for $\zeta<1$,
\begin{equation*}
  \omega_{j+1}\ \ge\ \omega_j\,(1+\zeta_j)=\omega_j+\frac{8\abar^2s^2}{\sigma_0^2\omega_j+2\abar\beta}.
\end{equation*}
The function $q(\omega)\eqdef\tfrac12\sigma_0^2\omega^2+2\abar\beta\,\omega$ is convex and increasing on $(0,\infty)$, since $\sigma_0$ and $\beta$ do not both vanish, and $q'(\omega)=\sigma_0^2\omega+2\abar\beta$, so that
\begin{equation*}
  q(\omega_{j+1})-q(\omega_j)\ \ge\ q'(\omega_j)\,(\omega_{j+1}-\omega_j)\ \ge\ 8\abar^2s^2 .
\end{equation*}
Define $\underline\omega(n)$ for $n\ge0$ by $q(\underline\omega(n))=q(\omega_1)+8\abar^2s^2n$; by induction, $\omega_j\ge\underline\omega(j-1)$.
This is the discrete form of $\dot\omega=8\abar^2s^2/(\sigma_0^2\omega+2\abar\beta)$, whose solution grows linearly in the number of pairs when $\sigma_0=0$ and as its square root when $\sigma_0^2\omega$ dominates the denominator.

Finally, we add up the regret.
By~\eqref{eq:gquad}, pair $j$ costs $g_++g_-\le2\abar(e_j^2+w_j^2)$, at most $4\abar m_j$ in expectation, and the first $T$ rounds lie in the first $n_T=\lceil T/2\rceil$ pairs.
As $1/\underline\omega$ is decreasing, the comparison $\omega_j\ge\underline\omega(j-1)$ gives, with $\omega_*\eqdef\underline\omega(n_T-1)$,
\begin{align}
  \E_\theta\Reg_T&\ \le\ 4\abar\sum_{j=1}^{n_T}m_j\ \le\ 4\abar\Bigl[m_1+\int_0^{n_T-1}\frac{dn}{\underline\omega(n)}\Bigr]\notag\\
  &\ =\ 4\abar m_1+\frac{\sigma_0^2(\omega_*-\omega_1)}{2\abar s^2}+\frac{\beta}{s^2}\ln\frac{\omega_*}{\omega_1},\label{eq:sumV}
\end{align}
where we substituted $\omega=\underline\omega(n)$ and $dn=q'(\omega)\,d\omega/(8\abar^2s^2)$.
Since $q(\omega_*)-q(\omega_1)=8\abar^2s^2(n_T-1)$ is at least $\tfrac12\sigma_0^2(\omega_*-\omega_1)^2$ and at least $2\abar\beta(\omega_*-\omega_1)$,
\begin{equation*}
  \sigma_0\,(\omega_*-\omega_1)\ \le\ 4\abar s\sqrt{n_T-1},\qquad\beta\,(\omega_*-\omega_1)\ \le\ 4\abar s^2(n_T-1).
\end{equation*}
With $n_T-1\le T/2$, $m_1=1/\omega_1=w_0^2$ and $s\le1$, the last two terms of~\eqref{eq:sumV} therefore satisfy
\begin{align*}
  \frac{\sigma_0^2(\omega_*-\omega_1)}{2\abar s^2}&\ \le\ \frac{2\sigma_0}{s}\sqrt{n_T-1}\ \le\ \frac{\sqrt2}{s}\,\sigma_0\sqrt T,\\
  \frac{\beta}{s^2}\ln\frac{\omega_*}{\omega_1}&\ \le\ \frac{\beta}{s^2}\ln\Bigl(1+\frac{2\abar w_0^2T}{\beta}\Bigr),
\end{align*}
and together with $4\abar m_1=4\abar w_0^2$ they give~\eqref{eq:upper}.
The minimax statement follows from~\eqref{eq:upper}, Theorem~\ref{thm:cost} and the $\cos^2$ prior used at the end of Appendix~\ref{app:thm1}. \qed

\end{document}